\documentclass[11pt]{article}
\usepackage[a4paper,margin=2.2cm]{geometry}
\usepackage{amsmath,amssymb,amsthm}
\usepackage{booktabs,longtable,array}
\usepackage{graphicx}
\usepackage[font=small,labelfont=bf]{caption}
\usepackage[section,above]{placeins}
\usepackage{enumitem}
\usepackage{adjustbox}
\usepackage{xcolor}
\usepackage{tikz}
\usetikzlibrary{arrows.meta}
\usepackage[numbers,sort&compress]{natbib}
\usepackage[colorlinks=true,linkcolor=blue!50!black,citecolor=blue!50!black]{hyperref}

\newtheorem{theorem}{Theorem}[section]
\newtheorem{lemma}[theorem]{Lemma}
\newtheorem{proposition}[theorem]{Proposition}
\newtheorem{corollary}[theorem]{Corollary}
\theoremstyle{definition}
\newtheorem{definition}[theorem]{Definition}
\theoremstyle{remark}
\newtheorem{remark}[theorem]{Remark}

\newcommand{\nmax}{n^{\max}}
\newcommand{\ncap}{n_{\mathrm{cap}}}
\newcommand{\bn}{\bar n}
\newcommand{\tv}{\tau^{v}}
\newcommand{\tw}{\tau^{w}}
\newcommand{\qb}{\bar q}
\newcommand{\rb}{\bar\rho}
\newcommand{\vb}{\bar v}
\newcommand{\Rmin}{\mathbb R_{\min}}
\newcommand{\KW}{\mathrm{KW}}
\newcommand{\DKW}{\mathrm{DKW}}
\newcommand{\CC}{\mathrm{CC}}
\newcommand{\DCC}{\mathrm{DCC}}

\begin{document}
\title{Speed caps and damping against stop-and-go waves on a ring road:\\
a min-plus algebra approach}
\author{Nadir Farhi\thanks{Corresponding author. E-mail address: \href{mailto:nadir.farhi@univ-eiffel.fr}{nadir.farhi@univ-eiffel.fr}}\\[1mm]
\small Cosys-Grettia, Univ Gustave Eiffel, F-77454 Marne-la-Vall\'ee, France}
\date{}
\maketitle

\begin{abstract}
Speed regulation, by variable speed limits or by the cruise control of equipped vehicles, is a main tool proposed to damp stop-and-go waves. We study it in cumulative-flow models of a ring road. Starting from the kinematic-wave model (KW), we introduce a damped model (DKW), a cruise-control model (CC) and their combination (DCC). CC caps every car at the asymptotic mean speed of the uncontrolled traffic. Writing the four models as one monotone recursion, we derive their limit flows in closed form with min-plus algebra and nonexpansive maps. The speed cap keeps the limit flow of KW and shortens the period of its asymptotic regime, while damping costs an explicit amount of flow. Simulations show that the cap alone cannot equalise the density, that damping equalises it at a flow cost, and that the combination equalises fastest. Calibrated on the Arizona ring experiments, KW reproduces the mean flow and the level of the oscillations. Damping is rejected, and the growth of the waves is out of reach of all models. An interactive simulator of the four models is available at \url{https://nadir-farhi.github.io/HighwayEnv-Ring-Cruise-Control/macroscopic.html}.
\end{abstract}


\section{Introduction}\label{sec:intro}

Traffic jams do not need a bottleneck to form. On a circular road, cars that start evenly spaced end up in stop-and-go waves once the density exceeds a critical value \citep{sugiyama2008,tadaki2013}, and similar waves travel upstream on freeways for kilometres. They waste fuel, reduce comfort and safety, and lower the flow. Two families of remedies regulate speed to damp them: variable speed limits set by the infrastructure \citep{hegyi2005,hegyi2008}, and the speed control of equipped vehicles, from adaptive cruise control to automated vehicles \citep{kesting2008,stern2018}. Field results are mixed: one controlled vehicle dissipated the waves on a ring of twenty cars \citep{stern2018}, but commercial adaptive cruise control systems turned out to be string unstable and to amplify disturbances \citep{gunter2020}. To design and assess such controls, one needs traffic models that are simple enough to be analysed exactly, in which a speed regulation can be written explicitly, and whose long-run flow and transient behaviour can be computed. The question this paper addresses is precise. If every car is capped at the average speed that the uncontrolled traffic would reach in the long run, what happens to the flow and to the waves? And what changes when the dynamics is damped?

We answer this question in cumulative-flow models of a ring road divided into sections. The state is the number $q_i(t)$ of cars that have entered section $i$ by time $t$. Each model writes $q_i(t)$ as a minimum of an upstream constraint (cars that have crossed the previous section) and a downstream constraint (free places released by the traffic ahead). The first model, KW, is Newell's kinematic-wave rule written between section boundaries. We then introduce three new models. DKW relaxes each update towards the KW value with a weight $\alpha$. CC adds a speed cap at the asymptotic mean speed $\bar v$ of KW. DCC combines both, and its variant DCC$^*$ takes its set speed from the damped model. All four are special cases of one recursion, which we analyse with min-plus algebra and the theory of nonexpansive maps. The theory is complemented by simulations and by a calibration on the Arizona ring experiments \citep{wu2019,ared2018}. A companion paper tests the same cruise-control rule in a microscopic simulator, where car following is unstable.

These models build on the kinematic-wave theory and its cell-based forms \citep{newell1993,daganzo1994,daganzo2005a}, on min-plus models of traffic on circular roads \citep{baccelli1992,farhi2009tgf,farhi2013phases}, on relaxation in second-order models \citep{payne1971,aw2000} and on the theory of nonexpansive maps \citep{crandall1980,kohlberg1980,krasnoselskii1955,mann1953}. On the application side, speed limits \citep{hegyi2008}, jam-absorption driving \citep{nishi2013} and automated vehicles \citep{stern2018} have been proposed to damp waves. What is missing, to our knowledge, is an exact analysis of a speed cap set at the equilibrium speed of the fundamental diagram inside a macroscopic model. Such an analysis would give the effect of the cap on the limit flow and on the asymptotic regime, and its interaction with damping. Section~\ref{sec:related} reviews this literature in more detail.

The contributions of the paper are the following.
\begin{enumerate}[label=(\roman*)]
\item \emph{New models.} We introduce the damped model DKW, the cruise-control model CC, and their combinations DCC and DCC$^*$, all written as one monotone recursion on cumulated flows (Sections~\ref{sec:model} and~\ref{sec:general}).
\item \emph{Limit flow in closed form.} For this recursion, with arbitrary sections, the cumulated flows stay at bounded distance from $\bar q\,t$ for an explicit limit flow $\bar q$, in which damping acts as an extra delay (Theorem~\ref{thm:limit}).
\item \emph{Effect of the speed cap.} CC has the same limit flow as KW, with a characterisation of when this holds for heterogeneous sections. It keeps the same uniform stationary regime, delays the traffic by a bounded number of cars, and shortens the period of the asymptotic regime (Theorems~\ref{thm:CC}--\ref{thm:perCC}).
\item \emph{Effect of damping and of the combination.} Damping lowers the limit flow by an explicit factor. DCC loses more flow than DKW in the congested regime with fewer than half the places occupied, and the corrected set speed of DCC$^*$ removes this extra loss (Theorems~\ref{thm:DKW}, \ref{thm:DCC}, \ref{thm:DCCstar} and~\ref{thm:order}).
\item \emph{Transient behaviour.} We prove non-expansiveness around the stationary regime for all models, periodicity for the undamped ones, and an invariance property showing that a full/empty pattern never equalises without damping (Propositions~\ref{prop:stab}, \ref{prop:lattice}, Theorems~\ref{thm:perKW}, \ref{thm:perCC}). Numerically, the combination of cap and damping equalises the density between $1.2$ and more than $4$ times faster than damping alone (Section~\ref{sec:compare}).
\item \emph{Calibration.} On the Arizona ring data, KW reproduces flow and oscillation level, while damping, which wins short-term prediction only as a smoother would, is rejected at the macroscopic level (Section~\ref{sec:calib}).
\end{enumerate}

The models also have clear limitations. They are first-order and monotone, hence nonexpansive. They can keep or damp a deviation from the stationary regime but never amplify it. They therefore do not reproduce the growth of stop-and-go waves seen in experiments and in car-following models. The cap is applied to every car, whereas field experiments often control a single vehicle. Partial penetration is left to the companion paper. The convergence of the damped models to the uniform state is observed numerically but proved only for unit delays. The damping depends on the time step unless $\alpha$ is chosen from a target relaxation time, and the set-speed delay must fall on the time grid for the theory to apply. Finally, the calibration uses eight experiments at nearly the same density, and the ring has no entries or exits.

The paper is organised as follows. Section~\ref{sec:related} reviews related work and Section~\ref{sec:prelim} the theoretical tools. Section~\ref{sec:model} describes the ring road, introduces the four models and collects the notation. Section~\ref{sec:general} writes them as one recursion and proves the general results on limit flow, ordering and stability. Sections~\ref{sec:KW} to~\ref{sec:DCC} study KW, DKW, CC and DCC in turn, each with numerical results, and Section~\ref{sec:compare} compares them. Section~\ref{sec:calib} calibrates the models on the Arizona ring experiments. Section~\ref{sec:summary} summarises the results, and Section~\ref{sec:discussion} discusses them and gives perspectives.

\section{Related work}\label{sec:related}

This work draws on two bodies of literature: traffic flow models and the mathematical tools used to analyse them, which shape our methodology, and the control of traffic waves by speed regulation, which motivates the application. We review both, concentrating on the works closest to a section-level, cumulative-flow model of a ring road.

The first-order model of Lighthill, Whitham and Richards describes traffic by the conservation of cars together with a relation between flow and density \citep{lighthill1955,richards1956}. Newell observed that, when this relation is triangular, the number of cars that have passed a point is the smaller of two delayed counts \citep{newell1993}. The first is the count at an upstream point one free-flow travel time earlier. The second is the count at a downstream point one backward-wave time earlier, plus the cars that fit in between. Daganzo turned this minimum principle into a variational problem, in which the solution is a least-cost path in space-time \citep{daganzo2005a,daganzo2005b}. Claudel and Bayen derived the equivalent Lax--Hopf formula with internal boundary conditions \citep{claudel2010a,claudel2010b}. On the numerical side, the cell transmission model is the corresponding finite-volume scheme \citep{daganzo1994}, with a supply--demand interpretation \citep{lebacque1996} and a lagged variant that reads the downstream state some steps earlier \citep{daganzo1999}. For a triangular diagram, cell-based models and cellular automata coincide with discretised kinematic waves \citep{daganzo2006}. Our kinematic-wave model KW is Newell's principle written between the boundaries of the sections of a ring, with the initial numbers of cars as initial condition. Its structure is therefore classical, and so is its limit flow, the triangular fundamental diagram. What the section-level form adds is a finite system of delayed recursions to which algebraic tools apply directly.

Those tools come from the theory of discrete event systems. Timed event graphs are linear in the min-plus (or max-plus) algebra. After a transient they become periodic, and their growth rate is a minimum (or maximum) circuit ratio given by a spectral theorem \citep{baccelli1992}. The theory extends beyond linearity to min-max functions, which still have a linear growth rate \citep{gaubert1998}, and to homogeneous monotone maps, for which a nonlinear Perron--Frobenius theory holds \citep{gaubert2004}. A map that is monotone and additively homogeneous is nonexpansive in the sup-norm \citep{crandall1980}, and the orbits of a nonexpansive piecewise-linear map grow linearly with a rate that does not depend on the initial point \citep{kohlberg1980}. Farhi, Goursat and Quadrat brought these tools to road traffic. With Petri nets and min-plus algebra, they modelled cars on circular roads and at a crossing, obtained the fundamental diagram as the eigenvalue of a min-plus system, and classified the traffic phases of road networks \citep{farhi2005,farhi2009tgf,farhi2013phases,farhi2009eigen}. A ring road was also written as a dynamic-programming equation \citep{farhi2010optimal}. Our models belong to this line, with one counter per section boundary rather than per car. KW and CC are min-plus linear and are covered by the cyclicity theorem. The damped models are not, but they remain monotone and homogeneous, which is all that our main proofs require.

Damping, in the form of a relaxation towards an equilibrium, is a standard ingredient of second-order macroscopic models, in which the speed relaxes towards the equilibrium speed of the fundamental diagram \citep{payne1971,whitham1974}. This class of models was criticised for non-physical behaviour \citep{daganzo1995} and repaired by the Aw--Rascle--Zhang model \citep{aw2000,zhang2002}. Relaxation also serves as a numerical device for conservation laws \citep{jin1995}. Mathematically, the damped update $(1-\alpha)x+\alpha F(x)$ is the Krasnosel'ski\u{\i}--Mann iteration of $F$, which converges to a fixed point when $F$ is nonexpansive and has one \citep{krasnoselskii1955,mann1953,ishikawa1976,edelstein1978,baillon1996}. In our models the relaxation acts on cumulated flows instead of speeds, and its effect on the limit flow turns out to be exactly an extra delay on every arc.

A different mechanism is needed to explain why stop-and-go waves form at all. In car-following models such as the optimal velocity model and the intelligent driver model, the uniform flow is linearly unstable above a critical density, and small perturbations grow into waves \citep{bando1995,treiber2000}. Reaction times destabilise the flow, while anticipation over several vehicles can compensate for them \citep{treiber2006}. In first-order models the uniform flow is stable, and wave formation requires an additional, for instance stochastic or behavioural, ingredient \citep{laval2010}. The models studied here share this limitation, and we state it precisely: being monotone and homogeneous, they cannot amplify a deviation from their stationary regime.

On the application side, variable speed limits are the classical infrastructure response to stop-and-go waves. \citet{hegyi2005} coordinated ramp metering and speed limits by model predictive control, and the SPECIALIST algorithm chooses speed limits from shock-wave theory so as to dissolve a wide moving jam \citep{hegyi2008}. Our CC model is closest in spirit to such speed limits, since it caps the speed at the equilibrium value given by the fundamental diagram. Vehicle-based controls act from inside the traffic instead. Jam-absorption driving lets one vehicle slow down early so as to reach a jam after it has dissolved \citep{nishi2013}, and adaptive cruise control was designed with congestion avoidance in mind \citep{kesting2008}. String stability, the property that disturbances do not grow along a platoon \citep{swaroop1996}, is however not guaranteed. The responses of adaptive and cooperative adaptive cruise control were modelled from experimental data by \citet{milanes2014}. Seven commercial 2018 systems, tested on more than $1200$ miles of driving, were all found string unstable \citep{gunter2020}. In contrast, \citet{stern2018} showed on a ring of more than twenty cars that controlling the speed of a single automated vehicle dissipates the waves.

Such ring experiments are also the natural benchmark for models of wave formation. Jams emerge without bottlenecks on the $230$~m circuit of \citet{sugiyama2008}, with $10$ to $40$ cars on the $314$~m circuit of \citet{tadaki2013}. They also emerge with $19$ to $22$ cars on the $260$~m ring of the Arizona experiments, whose trajectories and fuel rates are public \citep{wu2019,ared2018}. According to \citet{wu2019}, two of these runs include a controlled vehicle. Macroscopic models have been calibrated on trajectory and detector data mostly for short-term prediction, and \citet{fan2014} found the most accurate predictions with a data-fitted generalised Aw--Rascle--Zhang model. Our calibration adds a caveat for such comparisons on short road sections. With a few cars per section, a smooth predictor beats a frozen state for reasons unrelated to the dynamics. Prediction errors therefore must be compared with a smoothing baseline, and macroscopic features such as the flow variability discriminate better between models. The Introduction states how the present work is positioned with respect to this literature.

%=====================================================================
\section{Theoretical background}\label{sec:prelim}

The models of this paper are recursions on cumulated flows in which each new value is a minimum of delayed values plus constants, possibly averaged with the previous value. Three bodies of theory describe such recursions. Graph theory applies because the recursion is attached to a weighted graph whose circuits govern its growth. Min-plus algebra applies because the undamped recursions are linear in it. The theory of monotone, additively homogeneous maps still applies when damping destroys linearity. This section recalls only the definitions and results that the later proofs use, in that order, and ends with timed event graphs, which connect the algebra to traffic.

\subsection{Directed graphs}

The limit flow of every model will be a minimum over the circuits of a graph, and its proof constructs potentials on the nodes of that graph. We therefore start with the vocabulary of digraphs and with two elementary lemmas.

A \emph{digraph} $H=(V,A)$ has a finite node set $V$ and a set $A$ of arcs $a=(j\to i)$, parallel arcs being allowed. A \emph{walk} is a sequence of arcs in which each arc starts where the previous one ends. It is a \emph{circuit} if it ends where it starts, and an \emph{elementary circuit} if, moreover, it visits no node twice. The digraph is \emph{strongly connected} if every node can be reached from every other node by a walk. In a \emph{weighted} digraph each arc carries a real weight $w_a$, and the weight of a walk is the sum of the weights of its arcs.

Since every circuit decomposes, as a multiset of arcs, into elementary circuits, a minimum of ratios over all circuits reduces to elementary circuits thanks to the following inequality.

\begin{lemma}[mediant inequality]\label{lem:mediant}
If $E_r>0$ for $r=1,\dots,p$, then $\dfrac{\sum_r\theta_r}{\sum_rE_r}\ge\min_r\dfrac{\theta_r}{E_r}$.
\end{lemma}

\begin{proof}
With $\mu=\min_r\theta_r/E_r$, $\theta_r\ge\mu E_r$ for every $r$; sum over $r$.
\end{proof}

The second lemma, on Bellman's potentials, is the main tool of our proofs: it turns a condition on circuits into inequalities on the arcs, which is what an induction on time needs. The potential $c_i$ of a node is the weight of the heaviest walk that reaches it from a given set of starting nodes, as in the Bellman--Ford computation of longest paths. Such a maximum is finite only if going around a circuit never increases the weight, which is the assumption of the lemma. It then satisfies the triangle inequality $c_i\ge c_j+w_a$ on every arc, because one can always reach $i$ by first reaching $j$ and then using the arc $a$. Part (b) says that, when the starting set is a circuit of weight zero, every node has at least one arc on which this inequality is an equality, i.e.\ an arc through which its heaviest walk arrives.

\begin{lemma}[potentials]\label{lem:pot}
Let $H$ be a strongly connected weighted digraph in which every circuit has weight $\le0$. For a non-empty node set $S$, let $c_i$ be the maximum weight of a walk (of length $\ge0$) from a node of $S$ to $i$. Then:
\begin{enumerate}[label=(\alph*)]
\item $c_i$ is finite, $c_i\ge c_j+w_a$ for every arc $a=(j\to i)$, and $c_i\ge0$ for $i\in S$;
\item if $S$ is the node set of a circuit of weight $0$, every node $i$ has an arc $a=(j\to i)$ with $c_i=c_j+w_a$.
\end{enumerate}
\end{lemma}

\begin{proof}
(a) \emph{Finiteness.} By strong connectivity there is at least one walk from $S$ to $i$. If a walk visits a node twice, the part between the two visits is a circuit, of weight $\le0$ by assumption. Removing it gives a shorter walk from $S$ to $i$ whose weight is at least as large. Repeating this, every walk from $S$ to $i$ is dominated by a walk without repeated nodes. There are finitely many such walks, so the supremum defining $c_i$ is a maximum over a finite non-empty set, hence finite and attained.
\emph{Triangle inequality.} Let $a=(j\to i)$ and let $W_j$ be a walk from $S$ to $j$ of weight $c_j$. Appending $a$ gives a walk from $S$ to $i$ of weight $c_j+w_a$, so $c_i\ge c_j+w_a$.
\emph{Sign on $S$.} For $i\in S$ the empty walk, of weight $0$, starts in $S$ and ends at $i$, so $c_i\ge0$.

(b) Let $W$ be a walk from $S$ to $i$ of weight $c_i$. \emph{Case 1: $W$ has at least one arc.} Let $a=(j\to i)$ be its last arc and $W'$ the rest of $W$, a walk from $S$ to $j$. Then $w(W')\le c_j$ by definition of $c_j$, so $c_i=w(W')+w_a\le c_j+w_a$, and the reverse inequality is (a). Hence $c_i=c_j+w_a$. \emph{Case 2: $W$ is empty.} Then $i\in S$ and $c_i=0$. Since $S$ is the node set of a circuit $C$ of weight $0$, the walk that starts at $i$ and goes once around $C$ back to $i$ starts in $S$, has weight $0=c_i$ and at least one arc. It therefore also attains $c_i$, and Case~1 applies to it.
\end{proof}

\subsection{Min-plus algebra}

When there is no damping, our recursions involve only two operations, the minimum and the addition of a constant. In the min-plus algebra these become a sum and a product, and the recursions become linear, so that a spectral theorem describes their long-run behaviour, including its periodicity.

The min-plus semiring is $\Rmin=\mathbb R\cup\{+\infty\}$ with $a\oplus b=\min(a,b)$ and $a\otimes b=a+b$. The neutral elements are $+\infty$ for $\oplus$ and $0$ for $\otimes$. Matrices multiply by $(A\otimes B)_{ij}=\min_k(A_{ik}+B_{kj})$. A square matrix $A$ has a \emph{precedence graph}, with an arc $j\to i$ of weight $A_{ij}$ whenever $A_{ij}<+\infty$, and the entry $(A^{\otimes k})_{ij}$ is the minimal weight of a walk of length $k$ from $j$ to $i$. The matrix is \emph{irreducible} when its precedence graph is strongly connected, and the following theorem then holds.

\begin{theorem}[eigenvalue and cyclicity \citep{baccelli1992}, Ch.~3]\label{thm:cyclicity}
Let $A$ be irreducible. Then:
\begin{enumerate}[label=(\alph*)]
\item $A$ has a unique eigenvalue $\lambda=\min_C w(C)/|C|$, the minimum over circuits of the mean weight per arc. The circuits attaining it form the \emph{critical graph}.
\item There exist $K$ and $c\ge1$ such that $A^{\otimes(k+c)}=c\lambda\otimes A^{\otimes k}$ for all $k\ge K$. One can take for $c$ the \emph{cyclicity} of the critical graph: the least common multiple, over its strongly connected components, of the greatest common divisor of the lengths of the circuits of the component.
\item Consequently, for any finite $x(0)$, the orbit $x(k+1)=A\otimes x(k)$ satisfies $x(k+c)=x(k)+c\lambda$ for $k\ge K$, and $x_i(k)/k\to\lambda$ for every $i$.
\end{enumerate}
\end{theorem}

\subsection{Monotone, additively homogeneous maps}

Damping replaces a min-plus linear map $f$ by the average $(1-\alpha)x+\alpha f(x)$, which is no longer min-plus linear, so Theorem~\ref{thm:cyclicity} does not apply to the damped models. Two weaker properties survive, monotonicity and additive homogeneity, and they are enough to show that deviations never grow.

A map $f:\mathbb R^d\to\mathbb R^d$ is \emph{monotone} if $x\le y$ implies $f(x)\le f(y)$, and \emph{additively homogeneous} if $f(x+c\mathbf 1)=f(x)+c\mathbf 1$ for every $c\in\mathbb R$, where $\mathbf 1=(1,\dots,1)\in\mathbb R^d$ is the vector whose entries all equal $1$. Thus $x+c\mathbf 1$ adds the same constant $c$ to every entry of $x$. Min-plus linear maps have both properties, and so does any convex combination of such a map with the identity.

\begin{lemma}[Crandall--Tartar \citep{crandall1980}]\label{lem:nonexp}
A monotone, additively homogeneous map is nonexpansive in the sup-norm: $\|f(x)-f(y)\|_\infty\le\|x-y\|_\infty$.
\end{lemma}

\begin{proof}
With $c=\|x-y\|_\infty$, $y-c\mathbf 1\le x\le y+c\mathbf 1$, so $f(y)-c\mathbf 1\le f(x)\le f(y)+c\mathbf 1$.
\end{proof}

For nonexpansive piecewise affine maps, \citet{kohlberg1980} proved that $f^k(x)/k$ converges to the same limit for every starting point $x$. Our Theorem~\ref{thm:limit} below identifies this limit explicitly for the traffic recursions. When a nonexpansive map has a fixed point, the Krasnosel'ski\u{\i}--Mann iteration $(1-\alpha)x+\alpha f(x)$ with $0<\alpha<1$ converges to a fixed point \citep{krasnoselskii1955,mann1953,ishikawa1976}. We use this result only in a remark, since our delays prevent its direct application.

\subsection{Timed event graphs and counters}

Timed event graphs provide the bridge between the algebra above and traffic: their counters obey exactly the type of recursion we study, and their throughput is the min-plus eigenvalue.

A \emph{timed event graph} is a Petri net in which every place has exactly one input and one output transition. Each place $\pi$ carries $M_\pi$ initial tokens and a holding time $\tau_\pi$. Let $x_i(t)$ be the number of firings of transition $i$ by time $t$, its \emph{counter}. Under the earliest firing rule, each firing of $i$ consumes one token from every input place, so that
\[
x_i(t)=\min_{\pi:\ j\to i}\big[x_j(t-\tau_\pi)+M_\pi\big],
\]
This is a min-plus linear system with delays. After expanding every delay into a chain of unit delays, Theorem~\ref{thm:cyclicity} gives the classical \emph{throughput theorem}: if the graph is strongly connected and every circuit carries a token, then
\[
\lim_{t\to\infty}\frac{x_i(t)}{t}=\min_C\frac{\sum_{\pi\in C}M_\pi}{\sum_{\pi\in C}\tau_\pi}\qquad\text{for every }i.
\]
Section~\ref{sec:model} shows that the ring road is such an event graph, with one transition per section boundary.

%=====================================================================
\section{Traffic modelling}\label{sec:model}

This section describes the system studied in the rest of the paper: a ring road divided into sections, observed through the cumulated flows at the section boundaries. It then explains how the upstream and downstream constraints on these flows give the kinematic-wave model, how damping and cruise control modify it, and how the resulting four models are named. A table of notation closes the section.

\subsection{The ring road and the cumulated flows}

\begin{figure}[htbp]
\centering
\begin{tikzpicture}[scale=0.92, >=Stealth, font=\small]
  \def\Ri{2.6}\def\Ro{3.25}\def\Rm{2.925}
  % road
  \fill[black!8] (0,0) circle (\Ro); \fill[white] (0,0) circle (\Ri);
  % highlighted sections i-1, i, i+1 (traffic counter-clockwise)
  \fill[blue!10] (-45:\Ri) arc (-45:-15:\Ri) -- (-15:\Ro) arc (-15:-45:\Ro) -- cycle;
  \fill[orange!22] (-15:\Ri) arc (-15:15:\Ri) -- (15:\Ro) arc (15:-15:\Ro) -- cycle;
  \fill[blue!10] (15:\Ri) arc (15:45:\Ri) -- (45:\Ro) arc (45:15:\Ro) -- cycle;
  \draw[black!55] (0,0) circle (\Ro); \draw[black!55] (0,0) circle (\Ri);
  \foreach \a in {-165,-135,...,165} \draw[black!55] (\a:\Ri) -- (\a:\Ro);
  % section labels
  \node at (-30:3.62) {$i-1$}; \node at (30:3.62) {$i+1$};
  \node at (90:3.6) {$m$}; \node at (120:3.6) {$1$}; \node at (150:3.6) {$2$};
  \node at (60:3.6) {$\cdots$}; \node at (-75:3.6) {$\cdots$};
  % cars in section i
  \foreach \a in {-11,-4,3,10} \fill[black!75, rotate=\a] (\Rm-0.15,-0.1) rectangle ++(0.3,0.2);
  \foreach \a in {-39,-25} \fill[black!45, rotate=\a] (\Rm-0.15,-0.1) rectangle ++(0.3,0.2);
  \fill[black!45, rotate=31] (\Rm-0.15,-0.1) rectangle ++(0.3,0.2);
  % length of section i
  \draw[<->, thin] (-15:3.7) arc (-15:15:3.7); \node[right] at (0:3.78) {$l_i$};
  \node[right, align=left, font=\footnotesize] at (4.3,0) {section $i$:\\ $N_i(t)$ cars,\\ capacity $n^{\max}_i$};
  % detectors at the boundaries
  \draw[very thick, red!70!black] (-15:\Ri-0.08) -- (-15:\Ro+0.08); \node[red!70!black, right] at (-17:3.62) {$q_i(t)$};
  \draw[very thick, red!70!black] (15:\Ri-0.08) -- (15:\Ro+0.08); \node[red!70!black, right] at (17:3.62) {$q_{i+1}(t)$};
  % speeds in section i
  \draw[->, thick] (2.15,-0.4) -- (2.15,0.4); \node[above] at (2.15,0.4) {$v_i$};
  \draw[->, thick, dashed] (1.75,0.4) -- (1.75,-0.4); \node[below] at (1.75,-0.4) {$w_i$};
  % direction of traffic
  \draw[->, very thick, black!70] (200:2.05) arc (200:250:2.05); \node[align=center, font=\footnotesize] at (225:1.25) {direction\\of traffic};
  \node[align=center, font=\footnotesize] at (-0.2,0.55) {ring of length};
  \node[align=center, font=\footnotesize] at (-0.2,0.12) {$L=\sum_{i=1}^m l_i$};
  \node[font=\normalsize] at (-4.2,3.4) {(a)};
\end{tikzpicture}\\[5mm]
\begin{tikzpicture}[>=Stealth, font=\small, node distance=3.1cm]
  \tikzset{st/.style={circle, draw, minimum size=10mm, inner sep=0pt, fill=white}}
  \node[font=\normalsize] at (-2.2,1.6) {(b)};
  \node[st] (a) at (0,0) {$i-1$}; \node[st] (b) at (3.1,0) {$i$}; \node[st] (c) at (6.2,0) {$i+1$};
  \node at (-1.2,0) {$\cdots$}; \node at (7.4,0) {$\cdots$};
  \draw[->, thick] (a) to[bend left=28] node[above, font=\footnotesize, align=center] {$\tau^v_{i-1},\ n_{i-1}$} (b);
  \draw[->, thick] (b) to[bend left=28] node[above, font=\footnotesize, align=center] {$\tau^v_{i},\ n_{i}$} (c);
  \draw[->, thick, dashed] (b) to[bend left=28] node[below, font=\footnotesize] {$\tau^w_{i-1},\ \bar n_{i-1}$} (a);
  \draw[->, thick, dashed] (c) to[bend left=28] node[below, font=\footnotesize] {$\tau^w_{i},\ \bar n_{i}$} (b);
  \draw[->, thick, orange!80!black, dotted] (b) to[bend left=62] node[above, font=\footnotesize] {CC: $l_i/\bar v,\ n_i$} (c);
  \node[font=\footnotesize, align=left, right] at (8.0,0) {node $i$ = counter $q_i$\\ solid: cars\\ dashed: free places\\ dotted: set speed};
\end{tikzpicture}
\caption{(a) The ring road. Section $i$ has length $l_i$, free speed $v_i$, backward wave speed $w_i$ and capacity $n^{\max}_i$. It holds $N_i(t)$ cars, with $N_i(0)=n_i$. The detector at the entrance of section $i$ counts the cumulated flow $q_i(t)$. Traffic runs counter-clockwise, from section $i-1$ to section $i$, and section $m$ is followed by section $1$. (b) The corresponding graph $G$ of the recursion. Each section gives a forward arc (delay $\tau^v_i=l_i/v_i$, $n_i$ tokens) and a backward arc (delay $\tau^w_i=l_i/w_i$, $\bar n_i=n^{\max}_i-n_i$ tokens). Cruise control adds a parallel forward arc with the set-speed delay $l_i/\bar v$.}
\label{fig:ring}
\end{figure}
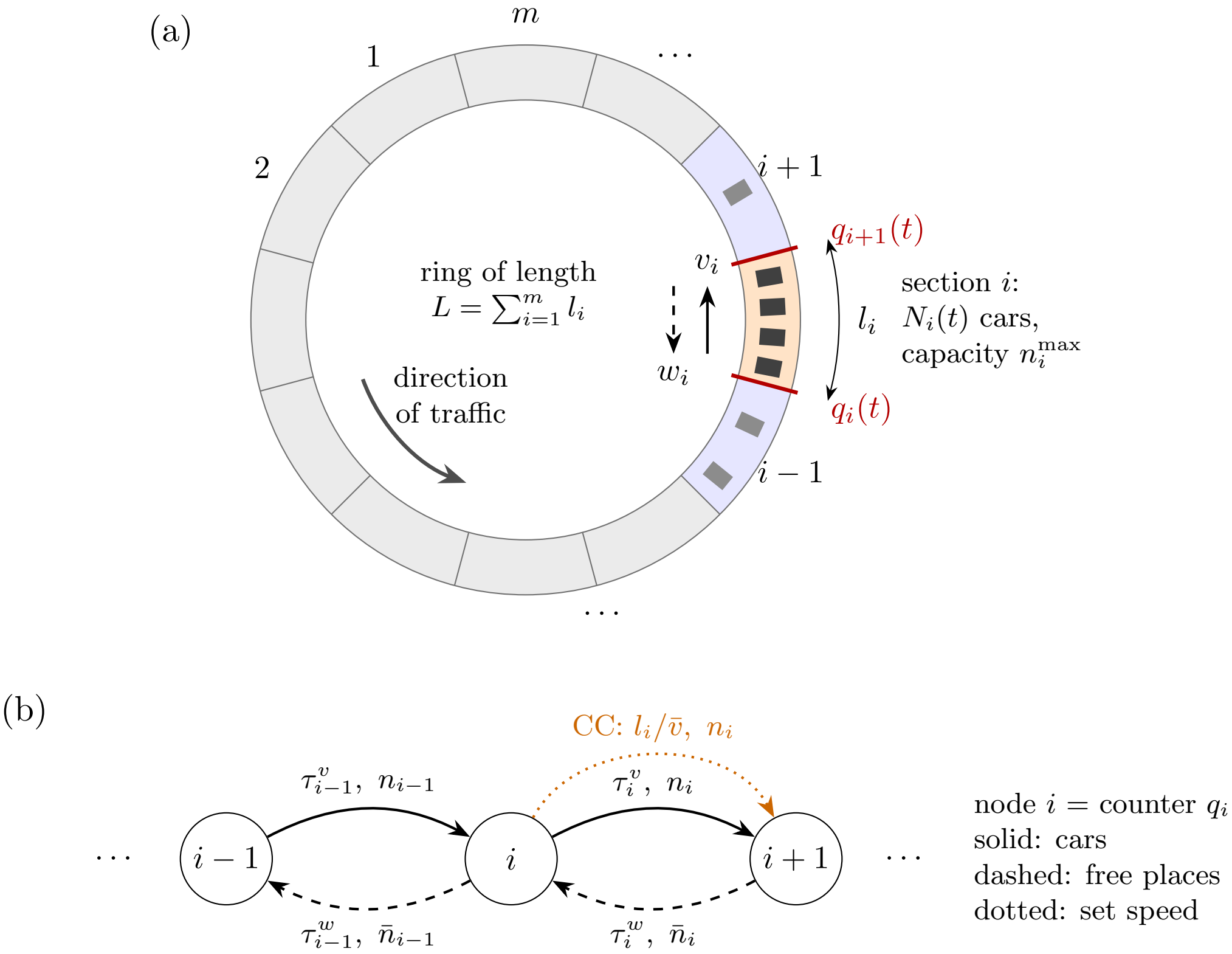

We consider a single-lane ring road divided into $m\ge2$ sections, numbered in the direction of traffic, section $m$ being followed by section $1$ (Figure~\ref{fig:ring}a). Section $i$ has length $l_i$, free speed $v_i$, backward wave speed $w_i$ and capacity $\nmax_i$, the largest number of cars it can hold. The ring has length $L=\sum_il_i$ and capacity $\ncap=\sum_i\nmax_i$. Initially section $i$ holds $n_i\in[0,\nmax_i]$ cars and has $\bn_i=\nmax_i-n_i$ free places, and the total number of cars $n=\sum_in_i$ is constant.

A detector at the entrance of each section counts the cars that enter it. Its count since time $0$ is the \emph{cumulated flow} $q_i(t)$, with $q_i(t)=0$ for $t\le0$. The number of cars in section $i$ is then
\[
N_i(t)=n_i+q_i(t)-q_{i+1}(t),
\]
and its density is $\rho_i(t)=N_i(t)/l_i$. The cumulated flows are the state of all our models. The occupancies and densities follow from them.

% Ring road and its graph (included in Section 4)

\subsection{Upstream and downstream constraints}

Two physical constraints limit the number of cars that can have entered section $i$ by time $t$. On the upstream side, a car can enter section $i$ only after crossing section $i-1$, which takes at least $\tv_{i-1}=l_{i-1}/v_{i-1}$. The cars that can enter by time $t$ are therefore at most the $n_{i-1}$ cars initially in section $i-1$ plus those that had entered it by $t-\tv_{i-1}$. On the downstream side, a car can enter section $i$ only if a place is free there. A place freed at the exit of section $i$ becomes available at its entrance after the time $\tw_i=l_i/w_i$ taken by the backward wave. Hence the cars that can enter by time $t$ are at most the $\bn_i$ initial free places plus the cars that had left section $i$ by $t-\tw_i$. Taking the largest value compatible with both constraints gives the kinematic-wave rule
\[
q_i(t)=\min\big\{\,q_{i-1}(t-\tv_{i-1})+n_{i-1},\ \ q_{i+1}(t-\tw_i)+\bn_i\,\big\},
\]
which is Newell's minimum principle \citep{newell1993} written between section boundaries.

In the language of Section~\ref{sec:prelim}, this rule is the counter equation of a timed event graph (Figure~\ref{fig:ring}b). Each section boundary is a transition, which fires when a car enters the section, so that its counter is $q_i$. Section $i-1$ gives a \emph{forward} place $i-1\to i$ with $n_{i-1}$ tokens (cars) and holding time $\tv_{i-1}$, and section $i$ gives a \emph{backward} place $i+1\to i$ with $\bn_i$ tokens (free places) and holding time $\tw_i$.

\subsection{Damping, cruise control and the four models}

Two modifications of the kinematic-wave rule are studied in this paper. \emph{Damping} replaces the new value by an average of the previous value and the kinematic-wave value, with weight $\alpha\in(0,1]$: cars react only partly to the room available at each step, which acts as a relaxation. \emph{Cruise control} caps every car at a set speed $\vb$, the asymptotic mean speed of the uncontrolled traffic. This adds a third, upstream, constraint in which the free travel time $\tv_{i-1}$ is replaced by the longer time $l_{i-1}/\vb$. Combining these two options gives the four models of Table~\ref{tab:names}, which are defined formally in Sections~\ref{sec:KW}--\ref{sec:DCC}.

\begin{table}[htbp]
\centering\small
\begin{adjustbox}{max width=\textwidth}
\begin{tabular}{p{0.3\textwidth}lp{0.45\textwidth}}
\toprule
Name & Abbr. & Description\\
\midrule
Kinematic-wave model & KW & upstream and downstream constraints, no damping\\
Damped kinematic-wave model & DKW & KW with damping weight $\alpha$\\
Cruise-control model & CC & KW with a speed cap at the asymptotic speed $\vb$\\
Damped cruise-control model & DCC & CC with damping weight $\alpha$\\
\quad corrected set speed & DCC$^*$ & DCC with the set speed taken from DKW\\
\bottomrule
\end{tabular}
\end{adjustbox}
\caption{The models studied in this paper, with their abbreviations. KW is the reference model. DKW, CC, DCC and DCC$^*$ are new. They are defined formally in Sections~\ref{sec:KW}--\ref{sec:DCC}.}
\label{tab:names}
\end{table}

KW is the reference: its structure is classical, and its limit flow is the triangular fundamental diagram. DKW, CC, DCC and DCC$^*$ are new. They answer three questions in turn: what damping alone does to the flow and to the waves (DKW), what a speed cap at the equilibrium speed does (CC), and whether the two mechanisms combine well (DCC and DCC$^*$).

\subsection{Notation}\label{sec:notation}

Table~\ref{tab:notation} collects the notation used throughout the paper.

\begin{longtable}{>{$}l<{$}p{0.55\textwidth}}
\caption{Notation.}\label{tab:notation}\\
\toprule
\text{Symbol} & Meaning\\
\midrule
\endfirsthead
\toprule
\text{Symbol} & Meaning\\
\midrule
\endhead
\bottomrule
\endfoot
m & number of sections of the ring; indices are taken modulo $m$\\
l_i,\ L=\sum_i l_i & length of section $i$ (m), length of the ring\\
v_i,\ w_i & free speed and backward wave speed of section $i$ (m/s)\\
\tv_i=l_i/v_i,\ \tw_i=l_i/w_i & free travel time and backward wave time of section $i$ (s)\\
\nmax_i,\ \ncap=\sum_i\nmax_i & capacity of section $i$ (cars), capacity of the ring\\
n_i,\ \bn_i=\nmax_i-n_i & initial number of cars and of free places in section $i$\\
n=\sum_in_i & total number of cars (constant)\\
n_s=n/m & mean number of cars per section\\
\rb=n/L,\ \rho_{\max}=\ncap/L & mean density, maximal density (veh/m)\\
\rho_c,\ q_{\rm cap} & critical density and capacity of the triangular diagram, eq.~\eqref{eq:rhoc}\\
q_i(t) & cumulated flow: number of cars that entered section $i$ during $(0,t]$; $q_i(t)=0$ for $t\le0$\\
N_i(t)=n_i+q_i(t)-q_{i+1}(t) & number of cars in section $i$ at time $t$\\
\rho_i(t)=N_i(t)/l_i & density of section $i$\\
\Delta t & time step of the recursion; all delays are positive multiples of $\Delta t$\\
d_v,\ d_w,\ d_c & delays $\tv$, $\tw$, $l/\vb$ in steps of $\Delta t$ (identical sections)\\
\alpha\in(0,1] & damping weight ($\alpha=1$: no damping)\\
\varepsilon=\Delta t(1-\alpha)/\alpha & relaxation time added by damping on each arc (s)\\
\qb & limit flow, $\qb=\lim_t q_i(t)/t$ (veh/s); indexed by the model: $\qb_\KW$, $\qb_\DKW$, \dots\\
\vb=\qb_\KW/\rb & asymptotic mean speed of KW, used as set speed in CC and DCC\\
\vb_\alpha=\qb_\DKW/\rb & asymptotic mean speed of DKW, used as set speed in DCC$^*$\\
A_i,\ a & set of arcs entering node $i$ in the recursion (R), and an arc of $A_i$\\
j(a) & origin node of arc $a$: $j(a)=i-1$ for a forward arc, $j(a)=i+1$ for a backward arc\\
d_a,\ \theta_a & delay (s) and number of tokens (cars $n_{i-1}$ or free places $\bn_i$) of arc $a$\\
G,\ F,\ B,\ Z_i & graph of the model, forward ring, backward ring, two-arc circuit of section $i$\\
\theta(C),\ D(C),\ |C| & tokens (cars or free places), total delay and number of arcs of a circuit $C$\\
E(C)=D(C)+\varepsilon|C| & effective delay of a circuit $C$ (Lemmas~\ref{lem:mediant} and~\ref{lem:circuits})\\
r & trial rate (veh/s) at which the arc weights are evaluated (proof of Theorem~\ref{thm:limit}, Proposition~\ref{prop:stat})\\
w_a(r)=r(d_a+\varepsilon)-\theta_a & weight of arc $a$ at rate $r$\\
c_i & potential (offset) of node $i$, Lemma~\ref{lem:pot}; stationary solutions are $f_i(t)=\qb t-c_i$\\
E_f(t) & largest deviation from a stationary solution $f$ over the last $d_{\max}$ seconds, Proposition~\ref{prop:stab}\\
d_{\max} & largest arc delay\\
p=n/\ncap & share of the ring capacity occupied by cars (Proposition~\ref{prop:lattice})\\
T_i(q)(t) & minimum on the right-hand side of the recursion (R), eq.~\eqref{eq:R}\\
P_\KW,\ P_\CC & period of the asymptotic regime of KW and CC, in time steps (Theorems~\ref{thm:perKW} and~\ref{thm:perCC})\\
\oplus,\ \otimes & min-plus addition ($\min$) and multiplication ($+$)\\
\sigma(t) & spatial standard deviation of $(N_1(t),\dots,N_m(t))$\\
\end{longtable}

%=====================================================================
\section{The general recursion}\label{sec:general}

Rather than analysing the four models one by one from scratch, we write them as special cases of a single recursion and prove the main results once. This section introduces that recursion, establishes its basic properties (monotonicity, conservation, bounds), proves the general limit-flow theorem, which is the backbone of all later results, and gives the comparison and stability tools used in the model sections. It ends with the setting of the simulations.

\subsection{The recursion (R)}

The four models differ only in the arcs that enter the minimum and in the damping weight. We therefore consider
\begin{equation}\label{eq:R}\tag{R}
\begin{gathered}
q_i(t)=(1-\alpha)\,q_i(t-\Delta t)+\alpha\,T_i(q)(t),\qquad t\in\Delta t\,\mathbb N_{>0},\\
T_i(q)(t)=\min_{a\in A_i}\big[q_{j(a)}(t-d_a)+\theta_a\big],
\end{gathered}
\end{equation}
with $q_i(t)=0$ for $t\le0$ and $0<\alpha\le1$. Here $A_i$ is the set of arcs entering node $i$, and each arc $a\in A_i$ goes from an origin node $j(a)$ to $i$ and carries a delay $d_a$ and a number of tokens $\theta_a$. The set $A_i$ is made of one or several \emph{forward} arcs, with origin $j(a)=i-1$, delay $d_a\ge\Delta t$ and tokens $\theta_a=n_{i-1}$ (the cars initially in section $i-1$). It also contains one \emph{backward} arc, with origin $j(a)=i+1$, delay $d_a=\tw_i$ and tokens $\theta_a=\bn_i$ (the free places initially in section $i$). Each term $q_{j(a)}(t-d_a)+\theta_a$ is therefore one of the upstream or downstream bounds of Section~\ref{sec:model} on the number of cars that can have entered section $i$ by time $t$, and $T_i(q)(t)$ is the tightest of them. The undamped models (KW, CC) have $\alpha=1$. KW and DKW have one forward arc, and CC and DCC have two.

\paragraph{Standing assumptions.} The results below hold under the following assumptions, the third one being used only when stated.
\begin{enumerate}[label=(A\arabic*)]
\item $0<n<\ncap$.
\item Every delay is a positive multiple of $\Delta t$.
\item \emph{Identical sections}: $l_i=l$, $v_i=v$, $w_i=w$, $\nmax_i=\nmax$, with $v>w$. Then $\tau_v=l/v$, $\tau_w=l/w$, $n_s=\rb l$ and
\begin{equation}\label{eq:rhoc}
\rho_c=\rho_{\max}\frac{w}{v+w},\qquad q_{\rm cap}=\frac{\nmax}{\tau_v+\tau_w}=\rho_{\max}\frac{vw}{v+w}.
\end{equation}
\end{enumerate}

\subsection{Basic properties}

Before studying the long run, we check that the recursion is physically meaningful: cumulated flows never decrease, cars are conserved, and every section stays between empty and full. We also show that, among several parallel forward arcs, only the slowest matters, which reduces CC and DCC to models with one forward arc.

\begin{lemma}[monotonicity]\label{lem:basic}
(a) $T$ is monotone. (b) For $t>0$, $q_i(t-\Delta t)\le q_i(t)\le T_i(q)(t)$; in particular $q_i$ is non-decreasing.
\end{lemma}

\begin{proof}
(a) is clear. (b) By induction on $t$. All delays are $\ge\Delta t$, so $T_i(q)(t)$ involves only times $\le t-\Delta t$, where $q$ is non-decreasing by induction. Thus $T_i(q)(t)\ge T_i(q)(t-\Delta t)\ge q_i(t-\Delta t)$ (for $t=\Delta t$, $T_i(q)(\Delta t)\ge0=q_i(0)$). Hence $q_i(t)$, a convex combination of $q_i(t-\Delta t)$ and $T_i(q)(t)$, lies between them.
\end{proof}

\begin{lemma}[conservation and bounds]\label{lem:bounds}
For all $t$: $\sum_iN_i(t)=n$ and $0\le N_i(t)\le\nmax_i$.
\end{lemma}

\begin{proof}
The sum telescopes. By Lemma~\ref{lem:basic}(b) and the backward arc, $q_i(t)\le q_{i+1}(t-\tw_i)+\bn_i\le q_{i+1}(t)+\bn_i$, so $N_i\le\nmax_i$. Every forward arc gives similarly $q_{i+1}(t)\le q_i(t)+n_i$, so $N_i\ge0$.
\end{proof}

\begin{lemma}[parallel arcs]\label{lem:parallel}
If several forward arcs go from $i-1$ to $i$, all with the same number of tokens $n_{i-1}$ and with delays in a set $D_{i-1}$, the solution of \eqref{eq:R} equals the solution with the single forward arc of delay $d^F_{i-1}=\max D_{i-1}$.
\end{lemma}

\begin{proof}
$q_{i-1}$ is non-decreasing and all these arcs carry the same tokens $n_{i-1}$, so $q_{i-1}(t-d)+n_{i-1}$ is smallest for the largest $d$. With different tokens, an arc with a shorter delay but fewer tokens could be the binding one. The two recursions have the same right-hand side along the solution, and each has a unique solution.
\end{proof}

We let $G$ be the digraph on the nodes $1,\dots,m$ with forward arcs $i\to i+1$ (delay $d^F_i$, tokens $n_i$) and backward arcs $i+1\to i$ (delay $\tw_i$, tokens $\bn_i$), as in Figure~\ref{fig:ring}b. Its circuits are few, which is what makes the limit flow explicit.

\begin{lemma}[elementary circuits]\label{lem:circuits}
The elementary circuits of $G$ are the forward ring $F$ ($\theta=n$, $D=\sum_id^F_i$, $|F|=m$), the backward ring $B$ ($\theta=\ncap-n$, $D=\sum_i\tw_i$, $|B|=m$) and the two-arc circuits $Z_i$ ($\theta=\nmax_i$, $D=d^F_i+\tw_i$, $|Z_i|=2$). For every $\varepsilon\ge0$,
\begin{equation}\label{eq:qbarG}
\min_C\frac{\theta(C)}{D(C)+\varepsilon|C|}=\min\Big\{\frac{n}{\sum_id^F_i+m\varepsilon},\ \frac{\ncap-n}{\sum_i\tw_i+m\varepsilon},\ \min_i\frac{\nmax_i}{d^F_i+\tw_i+2\varepsilon}\Big\}.
\end{equation}
\end{lemma}

\begin{proof}
Arcs join consecutive nodes only, so an elementary circuit goes once around the ring in one direction or joins two neighbours. A general circuit is a union of elementary ones, and Lemma~\ref{lem:mediant}, applied to the elementary circuits $C_1,\dots,C_p$ of the decomposition with $\theta_r=\theta(C_r)$ and $E_r=D(C_r)+\varepsilon|C_r|$, shows the minimum is attained on elementary circuits.
\end{proof}

\subsection{The limit flow}

The central result of the paper is that, for every model, the cumulated flows grow at one common rate, which can be computed from the three families of circuits of Lemma~\ref{lem:circuits}. For the undamped models this is the throughput theorem of event graphs. The point here is that it extends to damping, which simply adds a delay $\varepsilon$ to every arc. All the limit-flow formulas of Sections~\ref{sec:KW}--\ref{sec:compare} are corollaries.

\begin{theorem}[limit flow of (R)]\label{thm:limit}
Assume (A1)--(A2), let $0<\alpha\le1$, $\varepsilon=\Delta t(1-\alpha)/\alpha$, and let $\qb$ be the right-hand side of \eqref{eq:qbarG}. There is a constant $C$ such that
\[
|q_i(t)-\qb\,t|\le C\qquad\text{for all $i$ and $t$}.
\]
In particular $q_i(t)/t\to\qb$ at every intersection. Damping acts as an extra delay $\varepsilon$ on every arc.
\end{theorem}

\paragraph{Idea of the proof.} We look for solutions that grow linearly at a rate $r$, of the form $r\,t-c_i$, with a constant offset $c_i$ at each node. Inserting such a function in (R), the arc $a$ from $j$ to $i$ does not constrain it too much if $c_i-c_j\ge w_a(r)$, where
\[
w_a(r)=r\,(d_a+\varepsilon)-\theta_a
\]
is the \emph{weight of arc $a$ at the trial rate $r$}: $r(d_a+\varepsilon)$ is the number of cars that a flow $r$ sends through the arc during its delay $d_a$ increased by the relaxation time $\varepsilon$. The term $\theta_a$ is the number of tokens that the arc can supply. Offsets satisfying these inequalities exist, by Lemma~\ref{lem:pot}, if and only if every circuit has a non-positive weight, $r\,(D(C)+\varepsilon|C|)\le\theta(C)$, i.e.\ if $r$ does not exceed any circuit ratio. The largest such rate is $\qb$. At $r=\qb$ the potentials of Lemma~\ref{lem:pot} give a function $\qb t-c_i$ that stays below the solution (lower bound) and, shifted by a constant, one that stays above it (upper bound), which proves the theorem.

\begin{proof}
Throughout, $d_a$ is the delay (in seconds) and $\theta_a$ the number of tokens of arc $a$, as in \eqref{eq:R}, and $d_{\max}$ is the largest delay. For a rate $r\ge0$ we give each arc $a$ of $G$ the weight $w_a(r)=r(d_a+\varepsilon)-\theta_a$. The weight of a circuit $C$ is then $r\,(D(C)+\varepsilon|C|)-\theta(C)$. By (A1), every circuit carries tokens, so $\qb>0$. By definition of $\qb$ as the smallest ratio $\theta(C)/(D(C)+\varepsilon|C|)$, every circuit has weight $\le0$ at $r=\qb$, and a minimising circuit $C^*$ has weight $0$. For any $g_i(t)=\qb t-c_i$, using $\alpha\varepsilon=(1-\alpha)\Delta t$,
\begin{equation}\label{eq:star}
(1-\alpha)\,g_i(t-\Delta t)+\alpha\big(g_i(t)+\varepsilon\qb\big)=g_i(t).
\end{equation}
\emph{Lower bound.} Take the potentials of Lemma~\ref{lem:pot}(a) with $S$ all nodes: $c_i\ge0$ and $c_i-c_j\ge w_a(\qb)$ on every arc. Put $u_i(t)=\qb t-c_i$; then $u_i(s)\le0=q_i(s)$ for $s\le0$. If $u\le q$ before $t$, each arc gives $u_j(t-d_a)+\theta_a\ge u_i(t)+\varepsilon\qb$, so $T_i(u)(t)\ge u_i(t)+\varepsilon\qb$, and by monotonicity and \eqref{eq:star}, $q_i(t)\ge(1-\alpha)u_i(t-\Delta t)+\alpha T_i(u)(t)\ge u_i(t)$.

\emph{Upper bound.} Take the potentials of Lemma~\ref{lem:pot}(b) with $S$ the nodes of $C^*$: each node $i$ has a tight arc $a_i=(j\to i)$ with $c_i-c_j=w_{a_i}(\qb)$. Let $f_i(t)=\qb t-c_i+M$ with $M\ge\max_ic_i+\qb d_{\max}$, so that $f_i(s)\ge0=q_i(s)$ for $s\in(-d_{\max},0]$. The tight arc gives $T_i(f)(t)\le f_i(t)+\varepsilon\qb$, and if $q\le f$ before $t$, then $q_i(t)\le(1-\alpha)f_i(t-\Delta t)+\alpha T_i(f)(t)\le f_i(t)$.
\end{proof}

\begin{remark}[relaxation time]
The damped update is an exponential moving average: $q_i(t)=\alpha\sum_{s\ge0}(1-\alpha)^sT_i(q)(t-s\Delta t)$. Its mean delay is $\varepsilon=\Delta t(1-\alpha)/\alpha$, the relaxation time. Equivalently $\alpha=\Delta t/(\varepsilon+\Delta t)$. At fixed $\alpha$, $\varepsilon$ is proportional to $\Delta t$.
\end{remark}

\subsection{Comparison, stability and invariance}

The limit flow says nothing about the transient regime, which is where waves live. Three general tools describe it. An ordering of the cumulated flows of different models turns limit-flow comparisons into bounds on the number of cars lost. A stability result shows that no model amplifies a deviation from its stationary regime. An invariance property explains why some patterns never equalise without damping.

\begin{proposition}[ordering]\label{prop:order}
(a) Adding a forward arc to (R) can only decrease the solution. (b) If $0<\alpha\le\alpha'\le1$ and $q,q'$ solve (R) with the same arcs and weights $\alpha,\alpha'$, then $q\le q'$. Hence
\[
q^{\DCC}\le q^{\CC}\le q^{\KW},\qquad q^{\DCC}\le q^{\DKW}\le q^{\KW}\qquad\text{pointwise}.
\]
\end{proposition}

\begin{proof}
(a) Adding an arc decreases $T$. By induction and monotonicity, the solution with more arcs is smaller at every time. (b) Assume $q\le q'$ before $t$. By Lemma~\ref{lem:basic}(b), $q'_i(t-\Delta t)\le T_i(q')(t)$, hence
$q'_i(t)=q'_i(t-\Delta t)+\alpha'(T_i(q')(t)-q'_i(t-\Delta t))\ge(1-\alpha)q'_i(t-\Delta t)+\alpha T_i(q')(t)\ge(1-\alpha)q_i(t-\Delta t)+\alpha T_i(q)(t)=q_i(t)$.
\end{proof}

The ordering compares models with each other. To describe the transient of one model, we compare its solution with a reference trajectory in which nothing changes but time. We call \emph{stationary solution} of (R) a function of the form $f_i(t)=r\,t-c_i$, defined on the whole time grid $t\in\Delta t\,\mathbb Z$ (so without initial condition), that satisfies (R) at every time. In such a regime every cumulated flow grows at the same rate $r$, so the number of cars in each section, $N^f_i=n_i+f_i(t)-f_{i+1}(t)=n_i+c_{i+1}-c_i$, is constant: the traffic is in a steady state, possibly non-uniform. The next result says that such steady states exist, that they all move at the limit flow, and characterises their offsets by the arc weights of Theorem~\ref{thm:limit}.

\begin{proposition}[stationary solutions]\label{prop:stat}
Assume (A1)--(A2) and let $w_a(r)=r(d_a+\varepsilon)-\theta_a$.
\begin{enumerate}[label=(\alph*)]
\item A function $f_i(t)=r\,t-c_i$ is a stationary solution of (R) if and only if, at every node $i$,
\[
c_i-c_{j(a)}\ge w_a(r)\ \text{ for every arc }a\in A_i,
\]
with equality for at least one arc of $A_i$.
\item The rate of every stationary solution is the limit flow: $r=\qb$.
\item Stationary solutions exist: the potentials $c_i$ of Lemma~\ref{lem:pot}(b), computed at $r=\qb$ with $S$ the node set of a minimising circuit, define one.
\item The car numbers $N^f_i=n_i+c_{i+1}-c_i$ of a stationary solution are constant in time, and $|q_i(t)-f_i(t)|$ is bounded for every solution $q$ of (R).
\end{enumerate}
\end{proposition}

In words: in a steady state, the arcs on which the inequality of (a) is an equality are the binding constraints, those that actually limit the flow into each section, and the other arcs have slack. Following binding arcs backwards from any node must eventually close a circuit made only of binding arcs. Around such a circuit the flow is exactly its ratio $\theta(C)/(D(C)+\varepsilon|C|)$. Since no circuit can carry more than its ratio, this binding circuit is a slowest one. This is why every steady state moves at $\qb$.

\begin{proof}
(a) Since $f_i(t-\Delta t)=f_i(t)-r\Delta t$ and $(1-\alpha)\Delta t=\alpha\varepsilon$, the equation $f_i(t)=(1-\alpha)f_i(t-\Delta t)+\alpha T_i(f)(t)$ is equivalent to $T_i(f)(t)=f_i(t)+r\varepsilon$. For an arc $a\in A_i$ with origin $j=j(a)$,
\[
f_j(t-d_a)+\theta_a=r\,t-c_j-r\,d_a+\theta_a=f_i(t)+r\varepsilon+\big(c_i-c_j-w_a(r)\big),
\]
so $T_i(f)(t)=f_i(t)+r\varepsilon+\min_{a\in A_i}\big(c_i-c_{j(a)}-w_a(r)\big)$, and the equation holds if and only if this minimum is $0$, which is the condition of (a).

(b) Let $C$ be any circuit, with arcs $a_1,\dots,a_k$. Summing the inequalities of (a) along $C$, the offsets cancel and $0\ge\sum_kw_{a_k}(r)=r\,(D(C)+\varepsilon|C|)-\theta(C)$, so $r\le\theta(C)/(D(C)+\varepsilon|C|)$ for every circuit, i.e.\ $r\le\qb$. Conversely, choose at every node $i$ an arc of $A_i$ on which (a) is an equality, and follow these arcs backwards from any node. Since there are finitely many nodes, a node is eventually repeated. This closes a circuit $C'$ made of such arcs only. Summing the equalities along $C'$ gives $r\,(D(C')+\varepsilon|C'|)=\theta(C')$, so $r$ equals the ratio of $C'$, which is $\ge\qb$. Hence $r=\qb$.

(c) At $r=\qb$ every circuit has weight $\le0$ and the minimising circuit has weight $0$, so Lemma~\ref{lem:pot} applies. Part (a) of the lemma gives the inequalities, and part (b) gives an equality at every node, which is the condition of part (a).

(d) $N^f_i$ does not depend on $t$ by its formula. Both $q$ and $f$ are within a bounded distance of $\qb t-c_i$ by Theorem~\ref{thm:limit} and by (b), hence within a bounded distance of each other.
\end{proof}

Because the recursion has a memory of length $d_{\max}$, the largest delay, a deviation from a steady state is measured over a time window of that length rather than at a single time:

\begin{proposition}[stability]\label{prop:stab}
Let $q$ be a solution of (R), $f$ a stationary solution (Proposition~\ref{prop:stat}), and
\[E_f(t)=\max_i\max_{s\in[t-d_{\max},t]}|q_i(s)-f_i(s)|,\]
the largest deviation of $q$ from $f$, over all sections, during the last $d_{\max}$ seconds. Then $E_f$ is non-increasing in $t$. In particular $|N_i(t)-N^f_i|\le2E_f(0)$ for all $i$ and $t$.
\end{proposition}

The intuition is that each new value $q_i(t)$ is built from past values only, by taking a minimum of shifted values and averaging it with the previous value. Both operations preserve order and commute with adding the same constant to all inputs. Hence, if every past value of $q$ lies within $E$ of the corresponding value of $f$, the new value of $q$ lies within $E$ of the new value of $f$. The largest deviation can therefore be passed on, but never increased.

\begin{proof}
Fix $t>0$ and $i$. By \eqref{eq:R}, $q_i(t)=\Phi_i(x)$, where $x$ is the vector of the past values $q_j(s)$, $s\in[t-d_{\max},t-\Delta t]$, and
\[
\Phi_i(x)=(1-\alpha)\,x_{i,\,t-\Delta t}+\alpha\min_{a\in A_i}\big[x_{j(a),\,t-d_a}+\theta_a\big].
\]
Since $f$ is a stationary solution, $f_i(t)=\Phi_i(y)$, with $y$ the corresponding past values of $f$. The map $\Phi_i$ is monotone (it is non-decreasing in each argument) and additively homogeneous: adding a constant $c$ to every argument adds $(1-\alpha)c+\alpha c=c$ to the result. By Lemma~\ref{lem:nonexp}, $|\Phi_i(x)-\Phi_i(y)|\le\max|x-y|$, that is,
\[
|q_i(t)-f_i(t)|\le\max_j\max_{s\in[t-d_{\max},\,t-\Delta t]}|q_j(s)-f_j(s)|\le E_f(t-\Delta t),
\]
because $[t-d_{\max},t-\Delta t]\subset[t-\Delta t-d_{\max},t-\Delta t]$. Now the window $[t-d_{\max},t]$ of $E_f(t)$ consists of times in the window of $E_f(t-\Delta t)$, where the deviations are $\le E_f(t-\Delta t)$ by definition, and of the time $t$, where the deviation is $\le E_f(t-\Delta t)$ by the inequality above. Hence $E_f(t)\le E_f(t-\Delta t)$, and by induction $E_f(t)\le E_f(0)$. Finally $N_i(t)-N^f_i=(q_i(t)-f_i(t))-(q_{i+1}(t)-f_{i+1}(t))$, whose absolute value is at most $2E_f(t)\le2E_f(0)$.
\end{proof}

Thus deviations from a stationary regime never grow. Proposition~\ref{prop:stab} does not say that they decay. This is the question of \emph{equalisation}, studied model by model and compared in Section~\ref{sec:compare}.

\begin{proposition}[lattice invariance, undamped models]\label{prop:lattice}
Let $\alpha=1$ and $g>0$. If all $n_i$ and $\nmax_i$ are multiples of $g$, then $q_i(t)$ and $N_i(t)$ are multiples of $g$ for all $i,t$. In particular, if every section is initially full or empty ($n_i\in\{0,\nmax\}$, identical sections), then $N_i(t)\in\{0,\nmax\}$ for all $t$ and the spatial standard deviation stays
\[
\sigma(t)=\nmax\sqrt{p(1-p)},\qquad p=n/\ncap,
\]
so the density never equalises.
\end{proposition}

Without damping, the recursion only takes minima of past values and adds the integers $n_{i-1}$ and $\bn_i$, so it can never produce a fraction of the common ``quantum'' $g$ of these integers. A full/empty pattern, whose quantum is a whole section, therefore stays full/empty forever. Only its arrangement can change. Damping breaks this property, because the average $(1-\alpha)q_i(t-\Delta t)+\alpha T_i(q)(t)$ of two multiples of $g$ is in general not a multiple of $g$.

\begin{proof}
\emph{Multiples of $g$.} We show by induction on $t$ that every $q_i(t)$ is a multiple of $g$. For $t\le0$, $q_i(t)=0$. Let $t>0$ and assume the claim for all earlier times. With $\alpha=1$, $q_i(t)=T_i(q)(t)=\min_{a\in A_i}[q_{j(a)}(t-d_a)+\theta_a]$. Each $q_{j(a)}(t-d_a)$ is a multiple of $g$ by the induction hypothesis, since $d_a>0$, and each $\theta_a$ is $n_{i-1}$ or $\bn_i=\nmax_i-n_i$, a multiple of $g$ by assumption. Each term is thus a multiple of $g$, and so is their minimum. Then $N_i(t)=n_i+q_i(t)-q_{i+1}(t)$ is a multiple of $g$ too.

\emph{Full/empty patterns.} With $g=\nmax$, $N_i(t)$ is a multiple of $\nmax$ and lies in $[0,\nmax]$ by Lemma~\ref{lem:bounds}, so $N_i(t)\in\{0,\nmax\}$. By conservation, exactly $k=n/\nmax=pm$ sections are full at every time. The mean of $(N_1,\dots,N_m)$ is $p\nmax$, and its variance is
\[
\sigma^2=p\,(\nmax-p\nmax)^2+(1-p)\,(0-p\nmax)^2=(\nmax)^2\,p(1-p),
\]
which does not depend on $t$.
\end{proof}

\subsection{Simulation setting}\label{sec:setting}

Each model section ends with simulations that check the theorems and show what the theory does not cover, in particular the speed of equalisation. To make the models comparable, all simulations share one setting, with identical sections chosen to represent an urban expressway ring:
\[
\begin{gathered}
m=30,\ \ l=200\text{ m},\ \ v=90\text{ km/h},\ \ w=30\text{ km/h},\\
\nmax=20,\ \ \Delta t=8\text{ s},\ \ \alpha\in\{0.3,0.5,0.7\}.
\end{gathered}
\]
Then $\tau_v=8$~s $=1$ step, $\tau_w=24$~s $=3$ steps, $\rho_{\max}=100$~veh/km, $\rho_c=25$~veh/km ($n_s=5$), $q_{\rm cap}=0.625$~veh/s $=2250$~veh/h. The relaxation time is $\varepsilon=18.67$, $8$ and $3.43$~s for $\alpha=0.3$, $0.5$, $0.7$. Three initial conditions are used:
\begin{itemize}
\item \textbf{Random}: $n=240$ cars spread randomly (Dirichlet weights, fixed seed), $\rb=40$~veh/km, congested.
\item \textbf{Small platoon}: the first $m/4\approx8$ sections hold $8$ cars ($0.4\,\nmax$), the others are empty. This gives $n=64$ and $\rb=10.7$~veh/km (free flow).
\item \textbf{Full block}: the first $12$ sections are full, the others empty. This gives $n=240$ and $\rb=40$~veh/km (congested).
\end{itemize}
The full block has $12$ sections rather than $10$ so that the set speed of CC and DCC falls on the time grid (see Remark~\ref{rem:grid}). Random and block have the same $n$, hence the same limit flow in every model, and differ only in their transient. Limit flows are measured as the slope of $q_i(t)$ over the second half of a run of $10\,000$ steps ($80\,000$~s). Spatial deviations are measured by $\sigma(t)$.

The simulations of this paper can be reproduced and extended with an interactive simulator of the four models. The number and length of the sections and the damping weight can be changed, and the simulator displays the ring, the cumulated flows, the densities and the space-time diagram. It is available at \url{https://nadir-farhi.github.io/HighwayEnv-Ring-Cruise-Control/macroscopic.html}.

%=====================================================================
\section{The kinematic-wave model (KW)}\label{sec:KW}

KW is the reference model, without damping or cruise control. Its structure is classical, but establishing its limit flow and its asymptotic regime in our framework serves two purposes. It fixes the set speed $\vb$ used by the cruise-control models, and it gives the baseline against which damping and the speed cap are judged.

\begin{definition}[KW]
\begin{equation}\label{eq:KW}
q_i(t)=\min\big\{\,q_{i-1}(t-\tv_{i-1})+n_{i-1},\ \ q_{i+1}(t-\tw_i)+\bn_i\,\big\}.
\end{equation}
\end{definition}

It is the counter equation of the event graph of Section~\ref{sec:model}, and the recursion (R) with $\alpha=1$ and $d^F_i=\tv_i$.

\subsection{Limit flow and fundamental diagram}

Applying Theorem~\ref{thm:limit} to KW gives its limit flow as a function of the mean density, that is, its fundamental diagram. The asymptotic mean speed derived from it is the set speed of the cruise-control models.

\begin{theorem}[limit flow of KW]\label{thm:KW}
Assume (A1)--(A2).
\begin{enumerate}[label=(\roman*)]
\item \emph{Heterogeneous sections.}
\[
\qb_\KW=\min\Big\{\frac{n}{\sum_i\tv_i},\ \frac{\ncap-n}{\sum_i\tw_i},\ \min_i\frac{\nmax_i}{\tv_i+\tw_i}\Big\}.
\]
With the harmonic mean speeds $V_0=L/\sum_i\tv_i$, $W_0=L/\sum_i\tw_i$ and $C_0=\min_i\nmax_i/(\tv_i+\tw_i)$, this reads $\qb_\KW(\rb)=\min\{V_0\rb,\ W_0(\rho_{\max}-\rb),\ C_0\}$.
\item \emph{Identical sections.} The third term is redundant, and
\[
\qb_\KW(\rb)=\min\{v\,\rb,\ w(\rho_{\max}-\rb)\},\qquad \vb(\rb)=\frac{\qb_\KW}{\rb}=\min\Big\{v,\ w\Big(\frac{\rho_{\max}}{\rb}-1\Big)\Big\},
\]
a triangular fundamental diagram with maximum $q_{\rm cap}$ at $\rho_c$.
\end{enumerate}
\end{theorem}

\begin{proof}
Theorem~\ref{thm:limit} with $\alpha=1$ and Lemma~\ref{lem:circuits}. For identical sections, $n_s/\tau_v$ increases and $(\nmax-n_s)/\tau_w$ decreases in $n_s$, and they meet at the value $\nmax/(\tau_v+\tau_w)$. This value is the third term, which therefore never binds.
\end{proof}

\begin{figure}[t]
\centering
\includegraphics[width=0.9\textwidth]{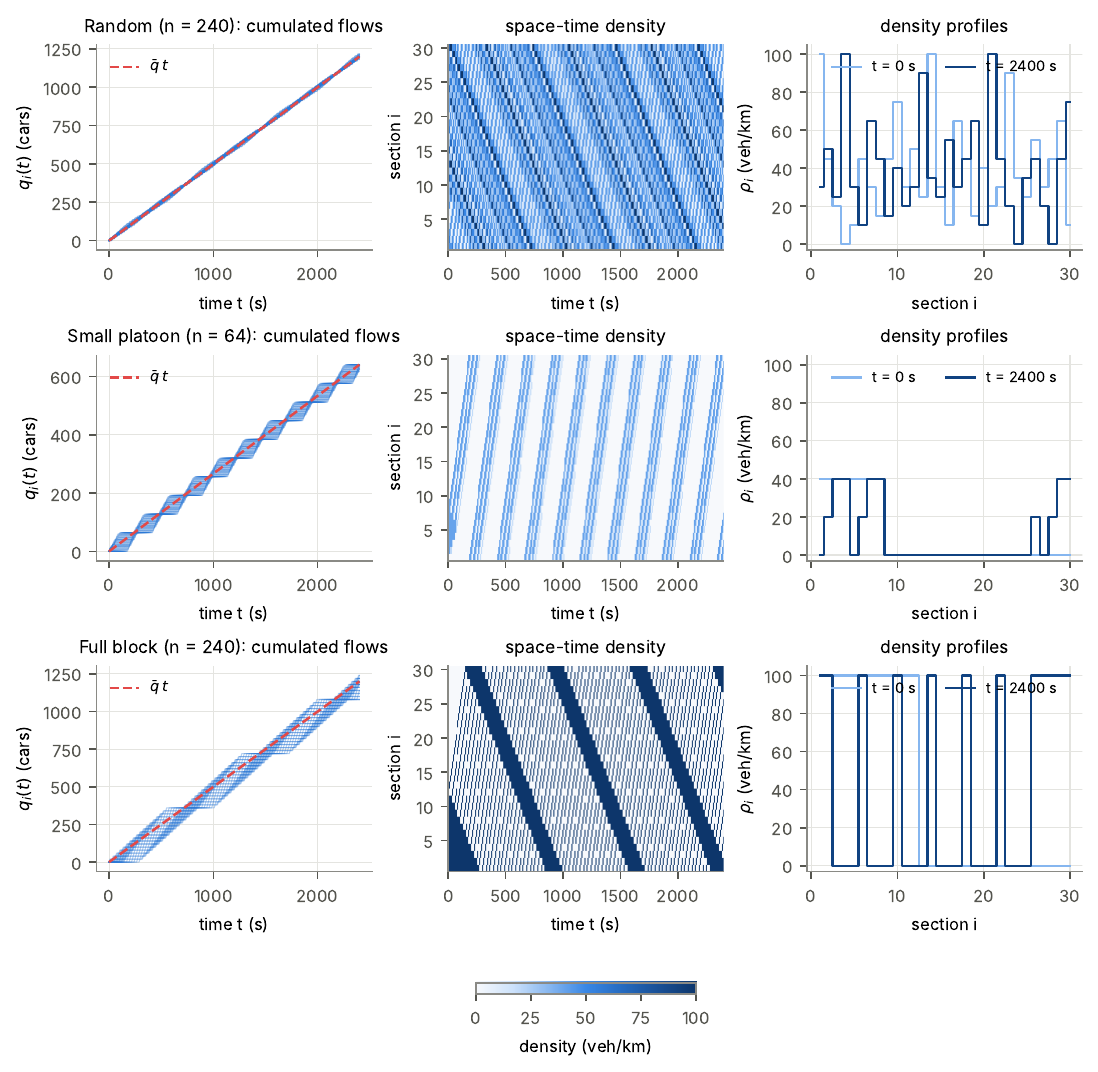}
\caption{KW. Rows: random, small platoon, full block. Left: cumulated flows $q_i(t)$ of the $30$ sections (thin lines) and $\qb_\KW t$ (dashed). Middle: space-time diagram of the density $\rho_i(t)$. Right: density profiles at $t=0$ and $t=2400$~s.}
\label{fig:kw}
\end{figure}

\subsection{Stationary and periodic regimes}

Knowing the long-run flow, we now ask what the traffic looks like in the long run. The answer has two parts: the only possible stationary state is the uniform one, but the solution does not converge to it. It becomes exactly periodic instead.

\begin{theorem}[stationary regime of KW]\label{thm:statKW}
Assume (A1)--(A3). Every stationary solution has uniform densities $N^f_i=n_s$, and $|q_i(t)-f_i(t)|$ is bounded.
\end{theorem}

\begin{proof}
A stationary solution satisfies $f_i(t)\le$ each term of the minimum: $c_i-c_{i+1}\ge\qb\tau_w-\bn_i$ (backward) and $c_i-c_{i-1}\ge\qb\tau_v-n_{i-1}$ (forward). If $\rb\ge\rho_c$, $\qb=(\nmax-n_s)/\tau_w$. Summing the backward inequalities gives $0\ge m\qb\tau_w-(\ncap-n)=0$, so all are equalities and $N^f_i=n_i+c_{i+1}-c_i=\nmax-\qb\tau_w=n_s$. If $\rb\le\rho_c$, the forward inequalities give $N^f_i=\qb\tau_v=n_s$ in the same way. Boundedness follows from Theorem~\ref{thm:limit}.
\end{proof}

In the next theorem, a \emph{period} of the asymptotic regime is an integer number of time steps $P$ after which the traffic repeats itself. Every cumulated flow has increased by the same number of cars, $P\qb\Delta t$, and every section holds the same number of cars as $P$ steps earlier. The theorem gives such a period, which we denote $P_\KW$. It is a multiple of the smallest period.

\begin{theorem}[periodic regime of KW]\label{thm:perKW}
Assume (A1)--(A3), and let $d_v=\tau_v/\Delta t$ and $d_w=\tau_w/\Delta t$ be the free travel time and the backward wave time of a section, in time steps. There is a time $T_0$ (the end of the transient) such that, for all $t\ge T_0$ and all $i$,
\[
q_i(t+P_\KW\Delta t)=q_i(t)+P_\KW\,\qb\,\Delta t,\qquad N_i(t+P_\KW\Delta t)=N_i(t),
\]
where the period $P_\KW$ (in time steps) can be taken as
\begin{itemize}
\item $P_\KW=m\,d_w$ in congestion ($\rb>\rho_c$): the time for a backward wave to go once around the ring;
\item $P_\KW=m\,d_v$ in free flow ($\rb<\rho_c$): the time for a car to go once around the ring at free speed;
\item $P_\KW=\gcd(d_v+d_w,\ m d_v,\ m d_w)$ at the critical density ($\rb=\rho_c$).
\end{itemize}
\end{theorem}

\begin{proof}
Replace an arc of delay $d$ steps by a chain of $d$ unit-delay arcs, with the tokens on the last one. The recursion becomes $x(k+1)=A\otimes x(k)$ with $A$ irreducible, and Theorem~\ref{thm:cyclicity}(c) applies, with the period given by the cyclicity $c$ of the critical graph. A circuit of the expanded graph has length equal to its delay in steps. For $\rb>\rho_c$ the ratios of $F$ and of the $Z_i$ exceed $\qb$ strictly, so the critical graph is $B$, of length $md_w$. For $\rb<\rho_c$ it is $F$, of length $md_v$. At $\rb=\rho_c$ all of $F$, $B$, $Z_i$ are critical. Since $q_i(t+P_\KW\Delta t)-q_i(t)$ does not depend on $i$, $N_i$ is periodic.
\end{proof}

\begin{corollary}[no equalisation in KW]
KW reaches an exactly periodic regime and stays in it: an initial non-uniformity never vanishes unless the periodic regime is stationary. Waves travel forward at speed $v$ in free flow and backward at speed $w$ in congestion.
\end{corollary}

\subsection{Numerical results}

The simulations confirm the limit flow and the periods predicted above, and show how the three initial conditions evolve when nothing damps them.

Figure~\ref{fig:kw} shows the three initial conditions. The fundamental diagram of KW is drawn with that of DKW in Figure~\ref{fig:dkwfd}. The measured limit flows match Theorem~\ref{thm:KW}: $0.5000$~veh/s ($1800$~veh/h) for random and block, $0.2667$~veh/s ($960$~veh/h) for the platoon. The measured periods are $90$ steps $=md_w$ ($720$~s) in the congested cases and $30$ steps $=md_v$ ($240$~s) for the platoon, as predicted by Theorem~\ref{thm:perKW}.

\begin{itemize}
\item \textbf{Random}: the initial profile is carried backward at speed $w$. The standard deviation $\sigma(t)$ oscillates between about $3.7$ and $5.2$ cars with period $720$~s and never decays.
\item \textbf{Small platoon} (free flow): the platoon travels forward, one section per step. The standard deviation $\sigma$ stays at $3.2$.
\item \textbf{Full block}: by Proposition~\ref{prop:lattice}, every section stays full or empty. The block breaks into an alternating pattern of full and empty sections, and $\sigma=20\sqrt{0.4\cdot0.6}=9.80$ for all $t$.
\end{itemize}

%\FloatBarrier
%=====================================================================
\section{The damped kinematic-wave model (DKW)}\label{sec:DKW}

KW never equalises an initial non-uniformity. The first new model asks whether damping does, and at what price. In DKW each update moves the cumulated flow only a fraction $\alpha$ of the way towards the kinematic-wave value, which models drivers who react gradually to the room available.

\begin{definition}[DKW]
For $0<\alpha<1$,
\begin{equation}\label{eq:DKW}
q_i(t)=(1-\alpha)\,q_i(t-\Delta t)+\alpha\min\big\{\,q_{i-1}(t-\tv_{i-1})+n_{i-1},\ \ q_{i+1}(t-\tw_i)+\bn_i\,\big\}.
\end{equation}
\end{definition}

\subsection{Limit flow}

By Theorem~\ref{thm:limit}, damping adds the relaxation time $\varepsilon$ to every arc. The first consequence is a loss of flow, which we now quantify. The second, the effect on the transient, is studied afterwards.

\begin{theorem}[limit flow of DKW]\label{thm:DKW}
Assume (A1)--(A2), and let $\varepsilon=\Delta t(1-\alpha)/\alpha$.
\begin{enumerate}[label=(\roman*)]
\item \emph{Heterogeneous sections.}
\[
\qb_\DKW=\min\Big\{\frac{n}{\sum_i\tv_i+m\varepsilon},\ \frac{\ncap-n}{\sum_i\tw_i+m\varepsilon},\ \min_i\frac{\nmax_i}{\tv_i+\tw_i+2\varepsilon}\Big\},
\]
and $\alpha\,\qb_\KW\le\qb_\DKW<\qb_\KW$.
\item \emph{Identical sections.}
\[
\qb_\DKW=\min\Big\{\frac{n_s}{\tau_v+\varepsilon},\ \frac{\nmax-n_s}{\tau_w+\varepsilon}\Big\},
\]
a triangular diagram with the effective speeds $v_\alpha=l/(\tau_v+\varepsilon)$ and $w_\alpha=l/(\tau_w+\varepsilon)$.
\end{enumerate}
\end{theorem}

\begin{proof}
The formula is Theorem~\ref{thm:limit}. The strict upper bound holds because $\varepsilon>0$ lengthens the minimising circuit of KW. For the lower bound, every arc delay is $\ge\Delta t$, so $|C|\Delta t\le D(C)$ and $D+\varepsilon|C|\le D(1+\varepsilon/\Delta t)=D/\alpha$. Hence each circuit ratio is $\ge\alpha$ times its undamped value. For identical sections the third term is redundant by the argument of Theorem~\ref{thm:KW}.
\end{proof}

\begin{proposition}[transient of DKW]\label{prop:DKW}
(a) $q^{\DKW}_i(t)\le q^{\KW}_i(t)$ for all $i,t$ (Proposition~\ref{prop:order}), and $q^{\KW}_i(t)-q^{\DKW}_i(t)\ge(\qb_\KW-\qb_\DKW)t-C$.
(b) Every stationary solution of DKW has uniform densities $N^f_i=n_s$ (identical sections), and the distance to it never increases (Proposition~\ref{prop:stab}).
\end{proposition}

\begin{proof}
(a) Theorem~\ref{thm:limit} for both models. (b) The critical circuit of DKW is $F$ or $B$. Summing the corresponding inequalities around it, as in Theorem~\ref{thm:statKW} with delays increased by $\varepsilon$, forces equality in each and $N^f_i=n_s$.
\end{proof}

\begin{remark}[what is not proved]
We do not prove that $N_i(t)$ converges to the uniform profile in DKW. Convergence follows from the Krasnosel'ski\u{\i}--Mann theorem \citep{krasnoselskii1955,mann1953,ishikawa1976} (Section~\ref{sec:prelim}) only when every delay equals one step. That theorem states that the averaged iteration $x\mapsto(1-\alpha)x+\alpha f(x)$ of a nonexpansive map $f$ with a fixed point converges to a fixed point, and DKW is then exactly such an averaged iteration. Here $d_w=3$, and the averaging acts only on the most recent value. The equalisation below is a numerical observation.
\end{remark}

\subsection{Numerical results}

The simulations measure what the theory leaves open, the speed of equalisation, and check the flow loss of Theorem~\ref{thm:DKW} for the three values of $\alpha$.

\begin{figure}[htbp]
\centering
\includegraphics[width=0.9\textwidth]{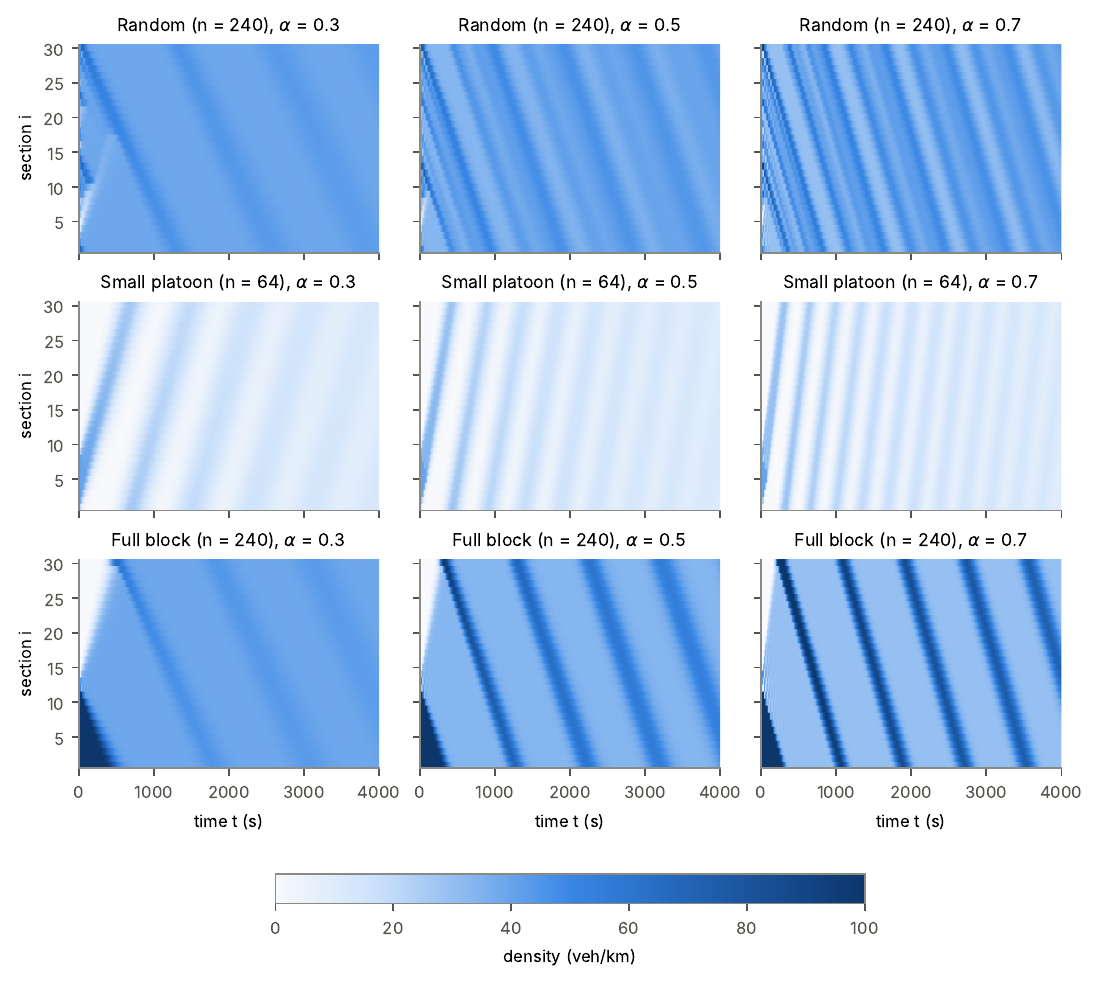}
\caption{DKW: space-time density diagrams for the three initial conditions (rows) and $\alpha=0.3,0.5,0.7$ (columns).}
\label{fig:dkwheat}
\end{figure}

\begin{figure}[htbp]
\centering
\includegraphics[width=\textwidth]{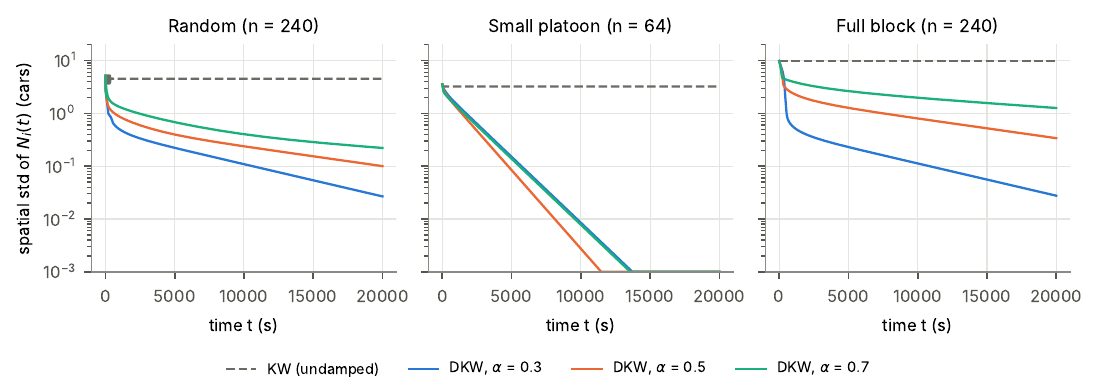}
\caption{Spatial standard deviation $\sigma(t)$ of $N_i(t)$ (log scale) for DKW and KW. The KW curve is averaged over one period ($720$~s) for readability.}
\label{fig:dkwstd}
\end{figure}

\begin{figure}[htbp]
\centering
\includegraphics[width=0.62\textwidth]{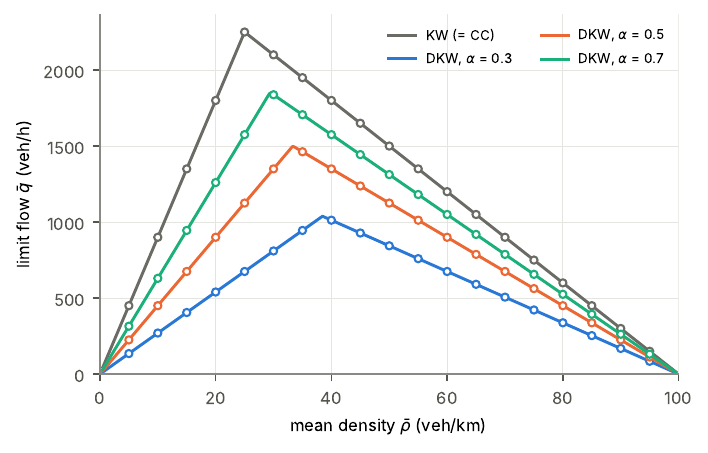}
\caption{Fundamental diagrams of KW and DKW: Theorems~\ref{thm:KW} and~\ref{thm:DKW} (lines) and simulated limit flows (circles) for $n_s=1,\dots,19$ cars per section.}
\label{fig:dkwfd}
\end{figure}

Table~\ref{tab:dkw} compares Theorem~\ref{thm:DKW} with the simulations, and Figures~\ref{fig:dkwheat}, \ref{fig:dkwstd} and~\ref{fig:dkwfd} show the dynamics. The cumulated flows of the $30$ sections grow with the slope $\qb_\DKW$ of Table~\ref{tab:dkw} and stay within a bounded band around $\qb_\DKW t$, as Theorem~\ref{thm:limit} guarantees. The band is wider for smaller $\alpha$, since the relaxation slows down the transient.

\begin{table}[htbp]
\centering\small
\begin{adjustbox}{max width=\textwidth}
\begin{tabular}{lccccc}
\toprule
 & & \multicolumn{2}{c}{$\qb$ (veh/s)} & flow loss & time to $\sigma<0.05$\\
Initial condition & $\alpha$ & formula & simulation & vs.\ KW & (s)\\
\midrule
random / block ($n=240$) & 1 (KW) & 0.5000 & 0.5000 & -- & never\\
 & 0.7 & 0.4375 & 0.4375 & 12.5\,\% & $55\,248$ / $>80\,000$\\
 & 0.5 & 0.3750 & 0.3750 & 25.0\,\% & $28\,120$ / $42\,352$\\
 & 0.3 & 0.2812 & 0.2812 & 43.8\,\% & $15\,560$ / $15\,776$\\
\midrule
small platoon ($n=64$) & 1 (KW) & 0.2667 & 0.2667 & -- & never\\
 & 0.7 & 0.1867 & 0.1867 & 30.0\,\% & $6768$\\
 & 0.5 & 0.1333 & 0.1333 & 50.0\,\% & $5760$\\
 & 0.3 & 0.0800 & 0.0800 & 70.0\,\% & $6912$\\
\bottomrule
\end{tabular}
\end{adjustbox}
\caption{DKW: limit flow (Theorem~\ref{thm:DKW}) against simulation, and time after which $\sigma(t)$ stays below $0.05$ car.}
\label{tab:dkw}
\end{table}

\begin{itemize}
\item \textbf{Damping equalises.} In all runs $\sigma(t)$ decays to $0$ (Figure~\ref{fig:dkwstd}), unlike KW. The decay is roughly exponential after a fast initial drop. Smaller $\alpha$ is faster in the congested cases.
\item \textbf{Damping is costly at $\Delta t=8$~s.} Because $\varepsilon$ scales with $\Delta t$, it is $18.7$~s at $\alpha=0.3$, more than twice the free travel time $\tau_v=8$~s. The free-flow loss is $\varepsilon/(\tau_v+\varepsilon)$, i.e.\ $70\,\%$ at $\alpha=0.3$. Choosing $\alpha=\Delta t/(\varepsilon+\Delta t)$ from a target relaxation time (e.g.\ $1$--$2$~s) would avoid this.
\item \textbf{The block dissolves.} Damping breaks the lattice invariance (Proposition~\ref{prop:lattice}), so the full block spreads into a smooth profile (Figure~\ref{fig:dkwheat}, bottom row).
\end{itemize}

%\FloatBarrier
%=====================================================================
\section{The cruise-control model (CC)}\label{sec:CC}

Damping equalises the density but costs flow. The second new model tests a different mechanism, which acts on speeds instead of on the update. Every car is capped at the asymptotic mean speed $\vb$ of KW. This is the speed a cruise control or a variable speed limit would aim at if it knew the long-run state of the uncontrolled traffic. The question is whether such a cap can regularise the traffic without reducing its flow.

\begin{definition}[CC]
Let $\vb=\qb_\KW/\rb$ be the asymptotic mean speed of KW. Every car is capped at the set speed $\vb$:
\begin{equation}\label{eq:CC}
q_i(t)=\min\big\{\,q_{i-1}(t-l_{i-1}/\vb)+n_{i-1},\ \ q_{i-1}(t-\tv_{i-1})+n_{i-1},\ \ q_{i+1}(t-\tw_i)+\bn_i\,\big\}.
\end{equation}
\end{definition}

By Lemma~\ref{lem:parallel}, CC is KW with forward delays $d^F_i=\max(\tv_i,l_i/\vb)$.

\subsection{CC and KW have the same limit flow}

The cap lengthens the forward delays, so it can only lower the limit flow. We show that it does not lower it at all for identical sections, and characterise exactly when this holds for heterogeneous sections.

\begin{theorem}[limit flow of CC]\label{thm:CC}
Under (A1)--(A2),
\[
\qb_\CC=\min\Big\{\frac{n}{\sum_id^F_i},\ \frac{\ncap-n}{\sum_i\tw_i},\ \min_i\frac{\nmax_i}{d^F_i+\tw_i}\Big\}\le\qb_\KW,
\]
with equality if and only if
(C1) $\vb\le v_i$ for every $i$, and (C2) $\nmax_i\ge\rb\,l_i+\qb_\KW\tw_i$ for every $i$.
\end{theorem}

\begin{proof}
The formula is Theorem~\ref{thm:limit}. Since $d^F_i\ge\tv_i$, each term is at most its KW counterpart. The second term is the backward ring ratio, $\ge\qb_\KW$. For the first: $l_i/\vb=l_i\rb/\qb_\KW$, so $\sum_il_i/\vb=n/\qb_\KW$, and $n/\sum_id^F_i\ge\qb_\KW$ iff $\sum_id^F_i\le\sum_il_i/\vb$. As $d^F_i\ge l_i/\vb$ termwise, this holds iff $d^F_i=l_i/\vb$ for all $i$, which is (C1). Under (C1), the third term is $\ge\qb_\KW$ iff $\nmax_i\ge\qb_\KW(l_i/\vb+\tw_i)=\rb l_i+\qb_\KW\tw_i$, which is (C2).
\end{proof}

\begin{remark}
Summing (C2) gives $\ncap\ge n+\qb_\KW\sum_i\tw_i$, with equality when $B$ is critical. With different sections, equality in the congested regime therefore forces $\nmax_i=\rb l_i+\qb_\KW\tw_i$ for each $i$, and in the free regime (C1) forces all $v_i$ to be equal.
\end{remark}

\begin{theorem}[equivalence of CC and KW, identical sections]\label{thm:equiv}
Assume (A1)--(A3). Then:
\begin{enumerate}[label=(\roman*)]
\item $\qb_\CC=\qb_\KW$ for every $\rb\in(0,\rho_{\max})$;
\item if $\rb\le\rho_c$, then $\vb=v$ and CC is identical to KW: $q^\CC\equiv q^\KW$;
\item if $\rb>\rho_c$, then $\vb<v$, and CC and KW have the same stationary solutions, with uniform densities $N^f_i=n_s$.
\end{enumerate}
\end{theorem}

\begin{proof}
(C1) holds because $\vb=\min\{v,w(\rho_{\max}/\rb-1)\}\le v$, and (C2) because $\qb_\KW\le(\nmax-n_s)/\tau_w$. This gives (i), and (ii) is immediate. (iii) Put $\tau_c=l/\vb=n_s/\qb>\tau_v$. A stationary solution of CC satisfies the control inequalities $c_i-c_{i-1}\ge\qb\tau_c-n_{i-1}$. Summing gives $0\ge m\qb\tau_c-n=0$, so $N^f_i=\qb\tau_c=n_s$. Conversely the stationary solution of KW has $N^f_i=n_s$, so its control term equals $f_i(t)$ and it solves \eqref{eq:CC}.
\end{proof}

\subsection{Periodic regime}

Since CC keeps the limit flow and the stationary state of KW, its effect must be on the transient. Like KW, CC is min-plus linear and becomes periodic. The cap changes the critical graph, and with it the period.

As in Theorem~\ref{thm:perKW}, a period is a number of time steps after which the traffic repeats itself in the asymptotic regime. We denote by $P_\CC$ the period of CC given below and compare it with the period $P_\KW$ of KW given by Theorem~\ref{thm:perKW}.

\begin{theorem}[periodic regime of CC]\label{thm:perCC}
Assume (A1)--(A3) and that the set-speed delay $d_c=l/(\vb\Delta t)$ is an integer number of time steps. Two cases arise, according to the mean density.
\begin{itemize}
\item \emph{Free flow and critical density} ($\rb\le\rho_c$): $\vb=v$, CC is identical to KW, and its period is $P_\CC=P_\KW$.
\item \emph{Congestion} ($\rho_c<\rb<\rho_{\max}$): there is a time $T_0$ such that $q_i(t+P_\CC\Delta t)=q_i(t)+P_\CC\,\qb\,\Delta t$ and $N_i(t+P_\CC\Delta t)=N_i(t)$ for all $t\ge T_0$ and all $i$, with
\[
P_\CC=\gcd(d_c+d_w,\ m\,d_c,\ m\,d_w).
\]
This period is at most $d_c+d_w$, and it is smaller than the period of KW in congestion, $P_\KW=md_w$ (Theorem~\ref{thm:perKW}), as soon as $d_c<(m-1)d_w$.
\end{itemize}
\end{theorem}

\begin{proof}
As in Theorem~\ref{thm:perKW}. For $\rb>\rho_c$, every circuit using a free forward arc has a ratio strictly above $\qb$. The control ring has ratio $n/(m\tau_c)=\qb$, $B$ has ratio $\qb$, and the circuits made of a control arc and a backward arc have ratio $\nmax/(\tau_c+\tau_w)=\qb$, since $\tau_c+\tau_w=(n_s+\nmax-n_s)/\qb$. These three families form one strongly connected critical graph, with circuit lengths $md_c$, $md_w$ and $d_c+d_w$.
\end{proof}

\begin{remark}[set speed on the grid]\label{rem:grid}
Assumption (A2) requires $l/\vb$ to be a multiple of $\Delta t$. With $\Delta t=8$~s, $l/\vb=24n_s/(\nmax-n_s)$~s in congestion, which is on the grid for $n_s\in\{5,8,10,15,\dots,19\}$ but not for the block of $10$ full sections ($n_s=6.67$, $l/\vb=1.5\Delta t$). Rounding the set-speed delay down to $1$ step makes CC equal to KW. Rounding it up to $2$ steps gives $\qb=0.4167$ instead of $0.5556$~veh/s, a loss of $25\,\%$ (both checked by simulation). This is why we use a block of $12$ sections.
\end{remark}

The bound on the number of cars by which the cap delays the traffic is a comparison between CC and KW. It is given with the other comparisons in Theorem~\ref{thm:gaps}.

\begin{figure}[htbp]
\centering
\includegraphics[width=0.9\textwidth]{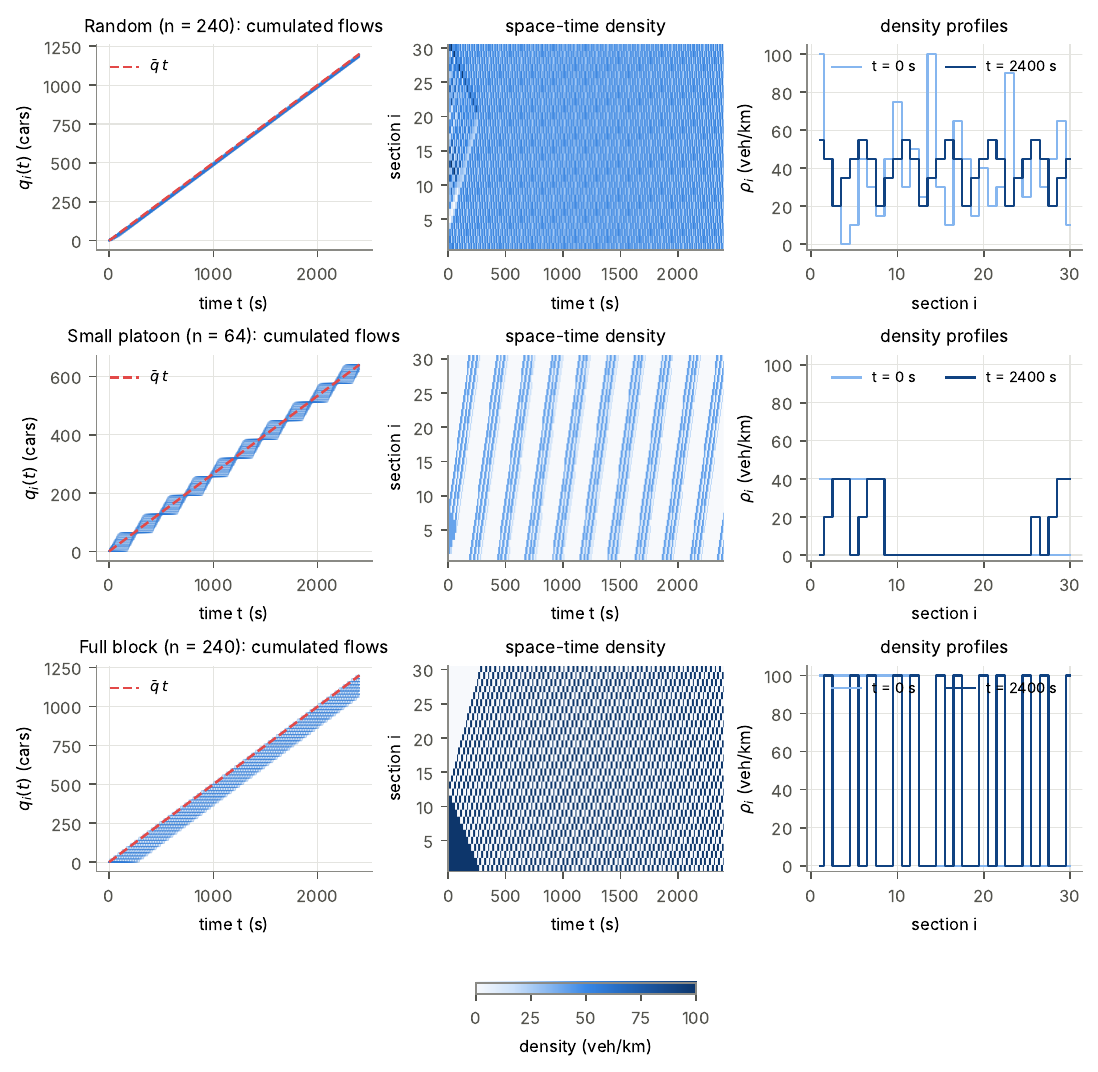}
\caption{CC. Rows: random, small platoon, full block. Left: cumulated flows and $\qb_\CC t$ (dashed). Middle: space-time density. Right: density profiles at $t=0$ and $2400$~s.}
\label{fig:cc}
\end{figure}

\subsection{Numerical results}

The simulations check the equality of the limit flows and the shorter period, and show how much the cap regularises each initial condition.

For random and block, $\vb=45$~km/h and $d_c=2$ steps. Theorem~\ref{thm:perCC} gives the period $P_\CC=\gcd(5,\,60,\,90)=5$ steps, that is $40$~s, against $90$ steps for KW. Both values are observed. The limit flows equal those of KW to $4$ digits. For the platoon (free flow) CC is KW (Theorem~\ref{thm:equiv}(ii)).

\begin{itemize}
\item \textbf{Random}: the speed cap halves the late spatial deviation, from an oscillation between $3.7$ and $5.2$ (KW) to a constant $\sigma=2.37$ after about $250$~s, the time for the capped traffic to reach its short-period regime. The profile does not become uniform. For the platoon and the block, the spatial standard deviations of KW and CC coincide.
\item \textbf{Full block}: the cap changes nothing to $\sigma=9.80$: by Proposition~\ref{prop:lattice} the sections stay full or empty. The pattern is only reorganised into a short-period (40~s) alternation (Figure~\ref{fig:cc}, bottom row).
\item \textbf{Small platoon}: identical to KW.
\end{itemize}

%\FloatBarrier
%=====================================================================
\section{The damped cruise-control model (DCC)}\label{sec:DCC}

The two previous sections show complementary mechanisms: damping equalises but costs flow, and the cap keeps the flow but does not equalise. The last model combines them, and asks whether the combination equalises faster than damping alone, and at what cost in flow. Because the set speed of CC is taken from the undamped model, we also introduce a variant, DCC$^*$, whose set speed is taken from the damped one.

\begin{definition}[DCC and DCC$^*$]
For $0<\alpha<1$, DCC is the damped version of CC:
\begin{equation}\label{eq:DCC}
q_i(t)=(1-\alpha)\,q_i(t-\Delta t)+\alpha\min\big\{\,\text{the three terms of \eqref{eq:CC}}\,\big\},
\end{equation}
with the set speed $\vb=\qb_\KW/\rb$ of the undamped model. DCC$^*$ uses instead the set speed of the damped model, $\vb_\alpha=\qb_\DKW/\rb$, with control delay $l/\vb_\alpha-\varepsilon$.
\end{definition}

\subsection{Limit flow}

The limit flow of DCC follows again from Theorem~\ref{thm:limit}. For identical sections it takes a simple closed form, which shows how the relaxation time and the occupancy of the sections combine. The corrected set speed of DCC$^*$ then restores the flow of DKW.

\begin{theorem}[limit flow of DCC]\label{thm:DCC}
Under (A1)--(A2), with $d^F_i=\max(\tv_i,l_i/\vb)$,
\[
\qb_\DCC=\min\Big\{\frac{n}{\sum_id^F_i+m\varepsilon},\ \frac{\ncap-n}{\sum_i\tw_i+m\varepsilon},\ \min_i\frac{\nmax_i}{d^F_i+\tw_i+2\varepsilon}\Big\},
\]
and $\alpha\,\qb_\CC\le\qb_\DCC<\qb_\CC$. For identical sections, with $\qb=\qb_\KW=\qb_\CC$,
\[
\qb_\DCC=\frac{\qb}{1+\varepsilon\,\qb/\min(n_s,\ \nmax-n_s)}.
\]
\end{theorem}

\begin{proof}
The formula and the bounds follow as in Theorem~\ref{thm:DKW}. For identical sections put $a=n_s$, $b=\nmax-n_s$, $\tau_c=l/\vb=a/\qb\ge\tau_v$. The three terms are $F=a/(\tau_c+\varepsilon)=\qb/(1+\varepsilon\qb/a)$, $B=b/(\tau_w+\varepsilon)$ and $Z=\nmax/(\tau_c+\tau_w+2\varepsilon)$.
\emph{Congested} ($\qb=b/\tau_w$): $B=\qb/(1+\varepsilon\qb/b)$ and $Z=\qb/(1+2\varepsilon\qb/(a+b))$. Since $2/(a+b)\le\max(1/a,1/b)$, the minimum is $\qb/(1+\varepsilon\qb/\min(a,b))$.
\emph{Free} ($\qb=a/\tau_v$, $\tau_c=\tau_v$): $\rb\le\rho_c<\rho_{\max}/2$ because $w<v$, so $a<b$. From $\tau_w\le b/\qb$ and $\tau_c+\tau_w\le(a+b)/\qb$ we get $B,Z>F$, and the minimum is $F=\qb/(1+\varepsilon\qb/a)$.
\end{proof}

\begin{theorem}[corrected set speed: DCC$^*$]\label{thm:DCCstar}
Identical sections; assume $l/\vb_\alpha-\varepsilon$ is a multiple of $\Delta t$. Then $l/\vb_\alpha-\varepsilon\ge\tau_v$ and $\qb_{\DCC^*}=\qb_\DKW$.
\end{theorem}

\begin{proof}
$\qb_\DKW=\min\{n_s/(\tau_v+\varepsilon),(\nmax-n_s)/(\tau_w+\varepsilon)\}$ gives $l/\vb_\alpha=n_s/\qb_\DKW\ge\tau_v+\varepsilon$, so the control delay is $\ge\tau_v$ and is the forward delay. The damped forward ring has ratio $n_s/(l/\vb_\alpha)=\qb_\DKW$ exactly. The backward ring has ratio $\ge\qb_\DKW$. The circuit $Z$ has ratio $\nmax/(n_s/\qb_\DKW+\tau_w+\varepsilon)\ge\qb_\DKW$ because $\nmax-n_s\ge\qb_\DKW(\tau_w+\varepsilon)$. Theorem~\ref{thm:limit} gives $\qb_{\DCC^*}=\qb_\DKW$.
\end{proof}

\begin{remark}[what is not proved]
Every stationary solution of DCC and DCC$^*$ has uniform densities (the critical circuit is a ring, as in Proposition~\ref{prop:DKW}), and the distance to it never increases (Proposition~\ref{prop:stab}). Convergence to it, and a faster equalisation than DKW, are only observed numerically (Section~\ref{sec:compare}).
\end{remark}

\subsection{Numerical results}

We check the limit-flow formula of Theorem~\ref{thm:DCC} and describe the dynamics of DCC. Its comparison with DKW, which is the main numerical question raised by this model, is made in Section~\ref{sec:compare}.

\begin{figure}[htbp]
\centering
\includegraphics[width=0.9\textwidth]{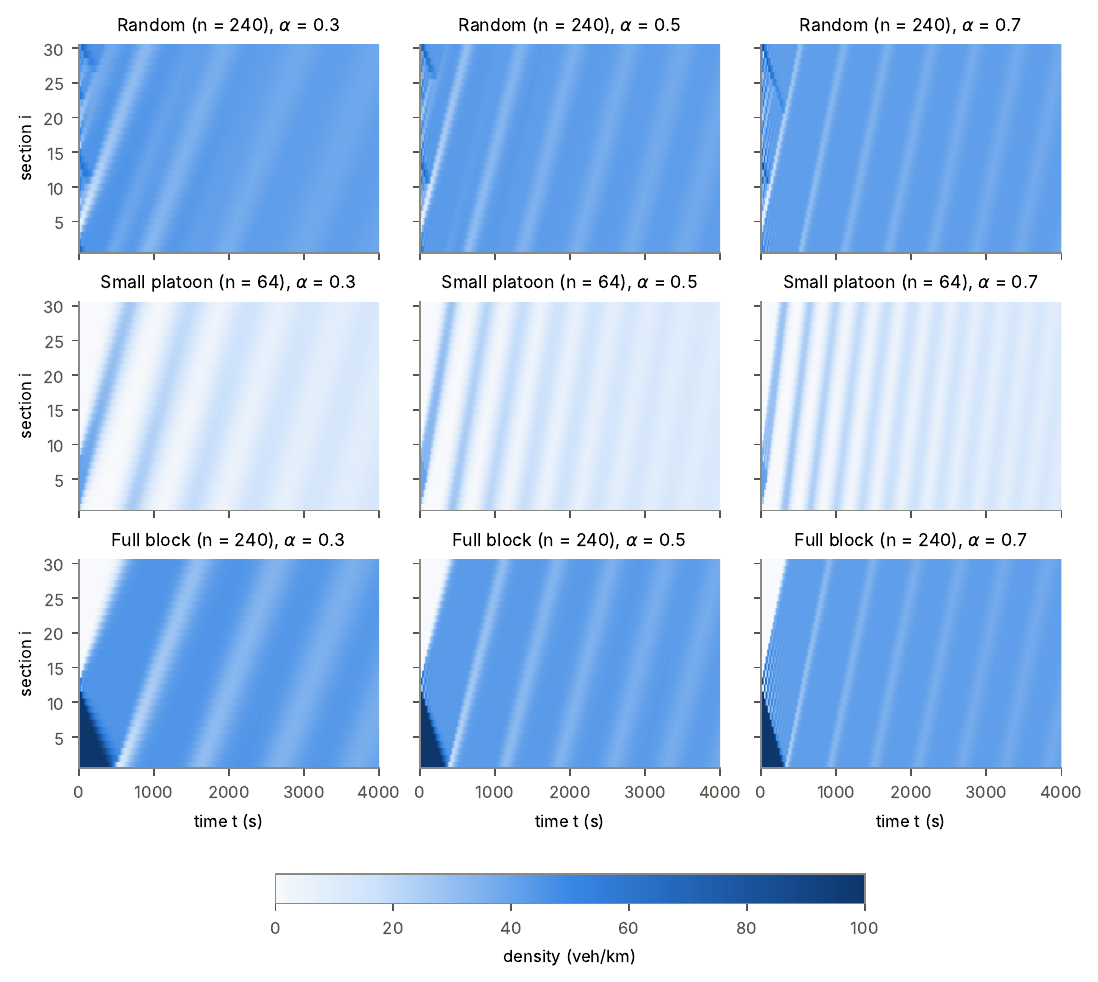}
\caption{DCC: space-time density diagrams for the three initial conditions (rows) and $\alpha=0.3,0.5,0.7$ (columns).}
\label{fig:dccheat}
\end{figure}

For random and block, $n_s=8<\nmax/2$, $\vb=45$~km/h and $d_c=2$ steps. The simulated limit flows equal Theorem~\ref{thm:DCC} to $4$ digits: $0.4118$, $0.3333$ and $0.2308$~veh/s for $\alpha=0.7$, $0.5$ and $0.3$. For the platoon (free flow) DCC is DKW. The corrected delay of DCC$^*$, $l/\vb_\alpha-\varepsilon$, equals $1.22$, $1.67$ and $1.86$ steps for $\alpha=0.3,0.5,0.7$: it is not on the grid, and rounding it gives either DKW ($1$ step) or DCC ($2$ steps). DCC$^*$ is therefore not simulated separately. The space-time diagrams (Figure~\ref{fig:dccheat}) show that every initial condition is smoothed into a uniform profile, the full block included. The cumulated flows of the $30$ sections align on $\qb_\DCC t$ after a short transient, with the slopes given above.

%\FloatBarrier
%=====================================================================
\section{Comparison of the models}\label{sec:compare}

Sections~\ref{sec:KW}--\ref{sec:DCC} studied each model on its own. This section puts them side by side, first for the limit flow, where the theory gives a complete ordering, then for the cumulated flows and the transient regime, where theory and simulations together show what each mechanism contributes. It prepares the calibration of Section~\ref{sec:calib}, which tests these differences against data.

\subsection{Limit flows}

The limit-flow formulas of the four models all come from Theorem~\ref{thm:limit}, with different forward delays and relaxation times, so they can be compared exactly. The next theorem gives the complete ordering for identical sections. It shows that the speed cap is free in the long run, that damping is not, and that their combination costs more than damping alone unless the set speed is corrected.

\begin{theorem}[ordering of the limit flows]\label{thm:order}
Assume (A1)--(A3) and $0<\alpha<1$. Then
\[
\alpha\,\qb_\KW\ \le\ \qb_\DCC\ \le\ \qb_{\DCC^*}=\qb_\DKW\ <\ \qb_\KW=\qb_\CC,
\]
where $\qb_{\DCC^*}=\qb_\DKW$ holds when the corrected set-speed delay is on the time grid. Moreover $\qb_\DCC=\qb_\DKW$ in the free regime ($\rb\le\rho_c$) and in the congested regime with $n_s\ge\nmax/2$, while $\qb_\DCC<\qb_\DKW$ in the congested regime with $n_s<\nmax/2$.
\end{theorem}

\begin{proof}
$\qb_\KW=\qb_\CC$ is Theorem~\ref{thm:equiv}(i), and $\qb_\DKW<\qb_\KW$ and $\alpha\qb_\KW\le\qb_\DKW$ are in Theorem~\ref{thm:DKW}. The same argument applied to DCC, together with $\qb_\CC=\qb_\KW$, gives $\alpha\qb_\KW\le\qb_\DCC$ (Theorem~\ref{thm:DCC}). $\qb_{\DCC^*}=\qb_\DKW$ is Theorem~\ref{thm:DCCstar}. $\qb_\DCC\le\qb_\DKW$ follows from Proposition~\ref{prop:order} and Theorem~\ref{thm:limit}. For the equality cases: in the free regime $\vb=v$ and DCC is DKW. In the congested regime with $n_s\ge\nmax/2$, both limit flows equal $(\nmax-n_s)/(\tau_w+\varepsilon)$, by Theorems~\ref{thm:DKW} and~\ref{thm:DCC}. In the congested regime with $n_s<\nmax/2$, Theorem~\ref{thm:DCC} gives $\qb_\DCC=\qb/(1+\varepsilon\qb/n_s)$, while $(\nmax-n_s)/(\tau_w+\varepsilon)=\qb/(1+\varepsilon\qb/(\nmax-n_s))>\qb_\DCC$ and $n_s/(\tau_v+\varepsilon)>n_s/(n_s/\qb+\varepsilon)=\qb_\DCC$ because $n_s/\qb=\tau_c>\tau_v$. Hence $\qb_\DKW>\qb_\DCC$.
\end{proof}

\begin{figure}[htbp]
\centering
\includegraphics[width=0.66\textwidth]{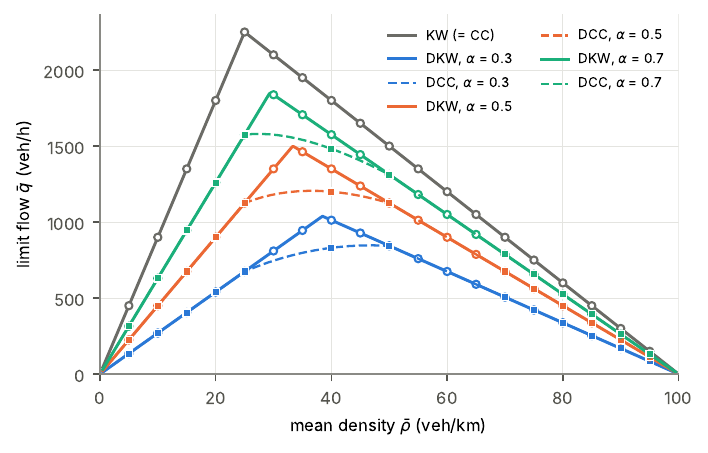}
\caption{Fundamental diagrams of KW ($=$ CC), DKW (solid) and DCC (dashed): theorems (lines) and simulations (circles for KW and DKW, squares for DCC where the set-speed delay is on the grid).}
\label{fig:dccfd}
\end{figure}

Table~\ref{tab:cmpflow} gives the four limit flows in the simulation setting, and Figure~\ref{fig:dccfd} the corresponding fundamental diagrams. The extra loss of DCC with respect to DKW is visible only between $\rho_c=25$ and $\rho_{\max}/2=50$~veh/km, where the sections are congested but less than half full. The random and block conditions ($40$~veh/km) lie in this range, but the platoon ($10.7$~veh/km) does not.

\begin{table}[htbp]
\centering\small
\begin{adjustbox}{max width=\textwidth}
\begin{tabular}{lccccc}
\toprule
Initial condition & $\alpha$ & KW & CC & DKW & DCC\\
\midrule
random / block ($n=240$) & 1 & 1800 & 1800 & -- & --\\
 & 0.7 & & & 1575 & 1482\\
 & 0.5 & & & 1350 & 1200\\
 & 0.3 & & & 1013 & 831\\
\midrule
small platoon ($n=64$) & 1 & 960 & 960 & -- & --\\
 & 0.7 & & & 672 & 672\\
 & 0.5 & & & 480 & 480\\
 & 0.3 & & & 288 & 288\\
\bottomrule
\end{tabular}
\end{adjustbox}
\caption{Limit flows (veh/h) of the four models in the simulation setting. The simulated values agree with the formulas to $4$ digits.}
\label{tab:cmpflow}
\end{table}

\subsection{Cumulated flows and transient regime}

A difference in limit flow means that the cumulated flows of two models drift apart linearly in time. Equal limit flows leave room for a bounded difference only. Combining the ordering of Proposition~\ref{prop:order} with Theorem~\ref{thm:limit} turns the previous theorem into such statements, which measure the cost of each mechanism in cars.

\begin{theorem}[cumulated-flow gaps]\label{thm:gaps}
Assume (A1)--(A3) and $0<\alpha<1$. There are constants $C_1,\dots,C_4$ such that, for all $i$ and $t$:
\begin{enumerate}[label=(\alph*)]
\item $0\le q^\KW_i(t)-q^\CC_i(t)\le C_1$, hence $|N^\KW_i(t)-N^\CC_i(t)|\le2C_1$: the speed cap delays the traffic by a bounded number of cars, uniformly in time;
\item $q^\KW_i(t)-q^\DKW_i(t)\ge(\qb_\KW-\qb_\DKW)\,t-C_2$: damping loses cars at a constant rate;
\item $q^\CC_i(t)-q^\DCC_i(t)\ge(\qb_\CC-\qb_\DCC)\,t-C_3$: DCC loses cars at the rate $\qb_\CC-\qb_\DCC>0$ compared with CC;
\item $0\le q^\DKW_i(t)-q^{\DCC^*}_i(t)\le C_4$ when the corrected set-speed delay is on the grid: with the corrected set speed, the cap costs only a bounded number of cars compared with damping alone.
\end{enumerate}
\end{theorem}

\begin{proof}
In each case Proposition~\ref{prop:order} gives the sign of the difference, and Theorem~\ref{thm:limit} applied to both models gives $|q_i(t)-\qb t|\le C$ for each. The limit flows are equal in (a) and (d) (Theorems~\ref{thm:equiv} and~\ref{thm:DCCstar}), which bounds the difference. They differ in (b) and (c) (Theorem~\ref{thm:order}), which gives the linear lower bound.
\end{proof}

\begin{figure}[htbp]
\centering
\includegraphics[width=\textwidth]{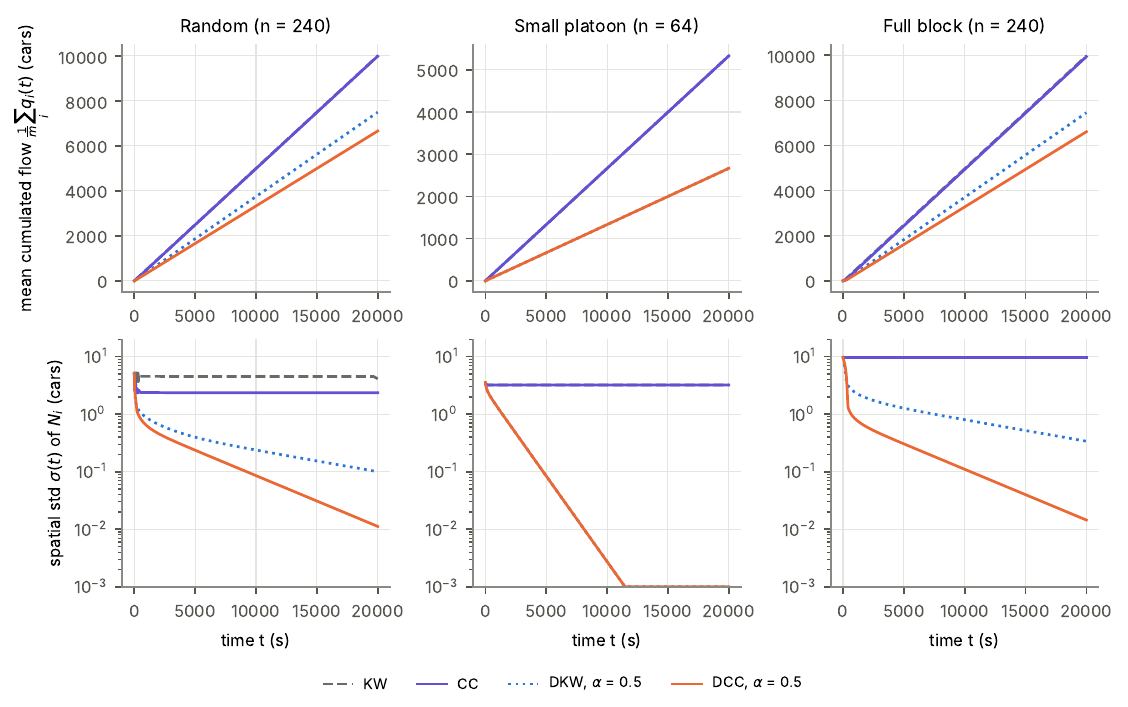}
\caption{The four models in the simulation setting ($\alpha=0.5$ for DKW and DCC). Top: mean cumulated flow over the sections. The KW and CC curves coincide, as do DKW and DCC for the platoon. Bottom: spatial standard deviation $\sigma(t)$ of the occupancies (log scale; moving average over $720$~s for the undamped models).}
\label{fig:cmp}
\end{figure}

The transient behaviours differ in kind. KW and CC are min-plus linear and become exactly periodic (Theorems~\ref{thm:perKW} and~\ref{thm:perCC}), so they never equalise an initial non-uniformity. The cap only shortens the period, from $md_w$ to $\gcd(d_c+d_w,md_c,md_w)$, and a full/empty pattern is invariant in both (Proposition~\ref{prop:lattice}). DKW and DCC are not periodic in general, their only stationary state is the uniform one, and deviations from it never grow (Propositions~\ref{prop:stab} and~\ref{prop:DKW}). Whether and how fast they decay is answered by the simulations of Table~\ref{tab:cmptrans} and Figure~\ref{fig:cmp}.

\begin{table}[htbp]
\centering\small
\begin{adjustbox}{max width=\textwidth}
\begin{tabular}{llcccc}
\toprule
 & & KW & CC & DKW, $\alpha=0.5$ & DCC, $\alpha=0.5$\\
\midrule
random & long-run regime & period $720$~s & period $40$~s & equalises & equalises\\
 & late $\sigma$ (cars) & $3.7$--$5.2$ & $2.37$ & $<0.001$ & $<0.001$\\
 & time to $\sigma<0.05$ & never & never & $28\,120$~s & $12\,648$~s\\
\midrule
small platoon & long-run regime & period $240$~s & period $240$~s & equalises & equalises\\
 & late $\sigma$ (cars) & $3.22$ & $3.22$ & $<0.001$ & $<0.001$\\
 & time to $\sigma<0.05$ & never & never & $5760$~s & $5760$~s\\
\midrule
full block & long-run regime & period $720$~s & period $40$~s & equalises & equalises\\
 & late $\sigma$ (cars) & $9.80$ & $9.80$ & $0.003$ & $<0.001$\\
 & time to $\sigma<0.05$ & never & never & $42\,352$~s & $13\,896$~s\\
\bottomrule
\end{tabular}
\end{adjustbox}
\caption{Transient regime of the four models in the simulation setting ($\alpha=0.5$ for the damped models): long-run regime, spatial standard deviation $\sigma$ of the occupancies at the end of an $80\,000$~s run, and time after which $\sigma$ stays below $0.05$ car.}
\label{tab:cmptrans}
\end{table}

\begin{figure}[t]
\centering
\includegraphics[width=\textwidth]{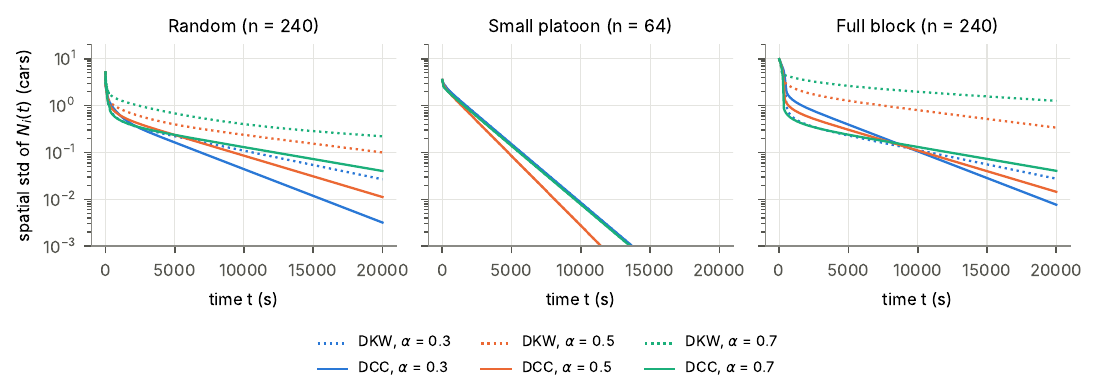}
\caption{Spatial standard deviation $\sigma(t)$ (log scale): DCC (solid) against DKW (dotted) for each $\alpha$. For the platoon the two models coincide.}
\label{fig:dccstd}
\end{figure}

Table~\ref{tab:dcc} and Figure~\ref{fig:dccstd} extend the comparison of the two damped models to the three values of $\alpha$. At equal $\alpha$, DCC reaches $\sigma<0.05$ between $1.2$ and more than $4$ times sooner than DKW in the congested conditions, the gain being largest for weak damping ($\alpha=0.7$). It pays for this with $6\,\%$ ($\alpha=0.7$), $11\,\%$ ($0.5$) and $18\,\%$ ($0.3$) of flow compared with DKW, the extra loss of Theorem~\ref{thm:order}, because its set speed comes from the undamped model. DCC$^*$ would remove this loss if its set speed were on the grid. In free flow the two damped models coincide.

\begin{table}[htbp]
\centering\small
\begin{adjustbox}{max width=\textwidth}
\begin{tabular}{lcccccc}
\toprule
 & \multicolumn{3}{c}{$\qb$ (veh/s), $n=240$} & \multicolumn{3}{c}{time to $\sigma<0.05$ (s), random / block}\\
\cmidrule(lr){2-4}\cmidrule(lr){5-7}
$\alpha$ & DCC formula & DCC simulation & DKW & DCC & DKW & ratio\\
\midrule
0.7 & 0.4118 & 0.4118 & 0.4375 & $18\,160$ / $18\,224$ & $55\,248$ / $>80\,000$ & $3.0$ / $>4.4$\\
0.5 & 0.3333 & 0.3333 & 0.3750 & $12\,648$ / $13\,896$ & $28\,120$ / $42\,352$ & $2.2$ / $3.0$\\
0.3 & 0.2308 & 0.2308 & 0.2812 & $9528$ / $12\,856$ & $15\,560$ / $15\,776$ & $1.6$ / $1.2$\\
\bottomrule
\end{tabular}
\end{adjustbox}
\caption{DCC against DKW for random and block ($n=240$). Flow formulas are Theorems~\ref{thm:DCC} and~\ref{thm:DKW}. For the platoon DCC equals DKW (Table~\ref{tab:dkw}).}
\label{tab:dcc}
\end{table}

\subsection{What each mechanism contributes}

The comparison can be summed up mechanism by mechanism.
\begin{itemize}
\item \textbf{The speed cap (CC)} costs no flow in the long run and only a bounded number of cars in the transient (Theorems~\ref{thm:order} and~\ref{thm:gaps}). It shortens the period of the asymptotic regime and reduces the oscillation of a random profile by about half, but it cannot equalise the density, and it leaves a full/empty pattern unchanged.
\item \textbf{Damping (DKW)} is what equalises: in every simulation the density becomes uniform. It costs flow at a constant rate, set by the relaxation time $\varepsilon=\Delta t(1-\alpha)/\alpha$, and its equalisation takes hours in congestion.
\item \textbf{The combination (DCC)} equalises the density faster than damping alone, but with the uncorrected set speed it loses more flow than DKW when the sections are congested and less than half full. The corrected set speed (DCC$^*$) gives back the flow of DKW.
\end{itemize}
These conclusions concern models in which deviations never grow. The next section confronts them with real ring experiments, in which they do.

%\FloatBarrier
\section{Calibration on the Arizona ring experiments}\label{sec:calib}

The theorems and simulations of the previous sections describe the models. Whether they describe traffic is a separate question. This section confronts the four models with the Arizona ring experiments, in which human drivers produced stop-and-go waves on a small circuit. We first extract cumulated flows from the trajectories and measure macroscopic features of the experiments, then calibrate the models in two ways: for short-term prediction of the section counts, and for the reproduction of macroscopic features. The two calibrations answer different questions and, as we shall see, give different verdicts on damping.

\subsection{Data}

The models need cumulated flows at section boundaries, whereas the experiments record vehicle trajectories. This subsection describes the data, the construction of the counts, and the features that summarise each experiment.

The Arizona Ring Experiments Dataset (ARED) \citep{wu2019,ared2018} contains eight experiments, A to H, with $19$ to $22$ cars on a circular track. Trajectories were extracted from a $360^\circ$ camera at $30$~Hz. The dataset is distributed under the CC BY-SA 3.0 licence. We used the unwrapped travelled distance of each car, subsampled at $2$~Hz. The circumference is $L=260$~m: with this value, the spacing between the last and the first car differs from the median spacing by less than $1$~m in every experiment.

\paragraph{Counts.} The ring is cut into $m=10$ sections of $l=26$~m. Counting the crossings of each section boundary gives the cumulated flows $q_i(t)$ and the occupancies $N_i(t)$ on a grid of $\Delta t=0.5$~s. Conservation $N_i(t)-N_i(0)=q_i(t)-q_{i+1}(t)$ holds exactly. At most $2$ backward crossings per experiment come from measurement noise.

\paragraph{Macroscopic features.} Table~\ref{tab:facts} gives the measured features. The backward wave speed is obtained from the Newell delay \citep{newell1993} $\tau$ at which a follower reproduces the speed of its leader (maximum of the cross-correlation of their speeds). With mean spacing $\bar s=L/n$ and mean speed $\bar v$, the jam spacing is $\delta=\bar s-\bar v\tau$ and the wave speed $w=\delta/\tau$.

\begin{table}[htbp]
\centering\small
\begin{adjustbox}{max width=\textwidth}
\begin{tabular}{lccccccccc}
\toprule
Exp. & $n$ & $\rb$ & $\bar v$ & flow & $\tau$ & $w$ & $1/\delta$ & \multicolumn{2}{c}{$\sigma_v$ (m/s)}\\
 & & (veh/km) & (m/s) & (veh/h) & (s) & (m/s) & (veh/km) & first third & last third\\
\midrule
A & 20 & 76.9 & 2.99 & 828 & 1.37 & 6.5 & 112 & 0.58 & 0.80 \\
B & 20 & 76.9 & 2.73 & 756 & 1.41 & 6.5 & 109 & 0.55 & 0.69 \\
C & 22 & 84.6 & 2.28 & 696 & 1.28 & 6.9 & 112 & 0.38 & 0.61 \\
D & 21 & 80.8 & 3.04 & 885 & 1.34 & 6.2 & 120 & 0.53 & 0.67 \\
E & 19 & 73.1 & 3.73 & 981 & 1.17 & 7.9 & 107 & 0.61 & 0.89 \\
F & 19 & 73.1 & 5.74 & 1510 & 0.37 & 30.8 & 87 & 0.52 & 1.72 \\
G & 21 & 80.8 & 5.38 & 1565 & 0.96 & 7.6 & 138 & 2.44 & 1.19 \\
H & 22 & 84.6 & 4.54 & 1383 & 1.02 & 7.0 & 139 & 2.09 & 1.18 \\
\bottomrule
\end{tabular}
\end{adjustbox}
\caption{Measured features of the eight experiments: number of cars, mean density, mean speed, flow, Newell delay $\tau$, backward wave speed $w$, jam density $1/\delta$, and spatial standard deviation of the speeds $\sigma_v$ over the first and last third of the run.}
\label{tab:facts}
\end{table}

Three facts organise what follows.
\begin{itemize}
\item \textbf{Two regimes.} At almost the same density, A--E flow at $700$--$980$~veh/h and F--H at $1380$--$1570$~veh/h. We calibrate the two groups separately.
\item \textbf{A consistent congested branch in A--E.} The Newell estimates are stable across A--E ($\tau\approx1.2$--$1.4$~s, $w\approx6.2$--$7.9$~m/s, $1/\delta\approx107$--$120$~veh/km). The triangular congested branch $q=w(1/\delta-\rb)$ with the group means ($w=6.8$~m/s, $1/\delta=112$~veh/km) reproduces the flows of A, C and E within $5\,\%$, and those of B and D within $15\,\%$. For F the estimated $\tau=0.37$~s is not plausible and we do not use it.
\item \textbf{Growing and decaying oscillations.} The speed dispersion grows during each of A--F: the stop-and-go waves amplify. It is halved during G and H, the two experiments in which, according to \citet{wu2019}, one vehicle is controlled to damp the waves.
\end{itemize}
By Proposition~\ref{prop:stab}, no model of this paper can amplify a deviation from its stationary regime. The growth observed in A--F is therefore out of reach of all four models. At best they can keep the oscillation level (KW, CC) or damp it (DKW, DCC).

\subsection{Calibration 1: short-term prediction}

The most common way to calibrate a macroscopic model is to start it from an observed state and compare its short-term predictions with the data. We do this first, and add simple baselines to judge whether the models predict better than naive rules.

\paragraph{Protocol.} Windows start every $10$~s. Each window starts at a time $t_0$ and is initialised with the observed occupancies $n_i=N_i(t_0)$. The delayed terms $q_j(t-d_a)$ of the recursion need, at the beginning of the window, values of the cumulated flows \emph{before} $t_0$. They are taken from the observed history $q_i(t_0+s)-q_i(t_0)$ for $s\le0$ (in practice $-d_{\max}\le s\le0$). These are the counts of the last seconds before the start of the prediction, re-zeroed at $t_0$. The model then predicts $q$ and $N$ over $60$~s. A safeguard keeps the predicted flows non-decreasing, since the observed history need not satisfy the model's inequalities. The delays $d_v,d_w$ are integers (steps of $0.5$~s), $\nmax$ and $\alpha$ are continuous. The loss is the sum of the RMSE of $N$ and of $q$, each divided by that of a baseline. It is minimised by differential evolution, with leave-one-experiment-out cross-validation within each group.

\paragraph{Baselines.} \emph{Frozen state}: $N_i(t)=N_i(t_0)$. \emph{Flow persistence}: each detector keeps the flow it measured over the previous $30$~s. \emph{Relaxation to the mean}: $N_i(t)=n_s+(N_i(t_0)-n_s)e^{-(t-t_0)/\tau}$, with $\tau$ chosen on the training experiments of each fold.

\begin{table}[htbp]
\centering\small
\begin{adjustbox}{max width=\textwidth}
\begin{tabular}{llcccccc}
\toprule
Group & Predictor & RMSE $N$ & RMSE $q$ & $v$ (m/s) & $w$ (m/s) & $\rho_{\max}$ (veh/km) & $\alpha$\\
\midrule
A--E & frozen / persistence & 0.719 & 1.377 & & & & \\
 & relaxation to mean & 0.531 & -- & & & & \\
 & KW & 0.641 & 1.620 & 3.7 & 4.7 & 131 & 1 \\
 & DKW & 0.545 & 1.550 & 13.0 & 26.0 & 126 & 0.11 \\
\midrule
F--H & frozen / persistence & 0.898 & 2.600 & & & & \\
 & relaxation to mean & 0.643 & -- & & & & \\
 & KW & 0.714 & 1.629 & 6.5 & 8.7 & 132 & 1 \\
 & DKW & 0.620 & 1.689 & 7.4 & 10.4 & 133 & 0.46 \\
\bottomrule
\end{tabular}
\end{adjustbox}
\caption{Short-term prediction ($60$~s): cross-validated RMSE (cars), pooled over the held-out experiments, and parameters fitted on the whole group. CC and DCC, also calibrated, are not shown: they do not improve on KW and DKW (see text).}
\label{tab:calib1}
\end{table}

\paragraph{Results} (Table~\ref{tab:calib1}). This calibration does not work as a test of the models, for the reasons below. We therefore report only the pooled errors.
\begin{itemize}
\item All four models beat the frozen state on $N$. The damped models do best (RMSE $0.545$ against $0.641$ for KW on A--E). CC and DCC do not improve on their uncapped versions. On A--E, CC reaches $0.617$ and DCC $0.545$, as DKW. On F--H, CC ($0.688$) and DCC ($0.626$) are slightly worse than DKW, and CC is the worst model on the flows ($1.994$).
\item \textbf{But the relaxation baseline does as well or better on A--E} ($0.531$), in every held-out experiment, and is only $1.5$--$4\,\%$ worse than DKW on F--H. With about $2$ cars per section, the counts are dominated by integer noise, and a smooth prediction lowers the RMSE whatever the dynamics. The gain of the damped models is largely this smoothing effect.
\item On the cumulated flows, pooled over A--E, no model beats flow persistence (persistence wins on B, D and E). Pooled over F--H, all models do.
\item The parameters are poorly identified: several fits sit at the bounds of the search range (for instance $w=26$~m/s for DKW on A--E), and $\alpha$ varies from $0.11$ to $0.46$ between groups and models.
\end{itemize}
Short-term prediction of section counts therefore does not discriminate between the models, nor identify their parameters.

\subsection{Calibration 2: macroscopic features}

Short-term prediction rewards smoothness, which favours damping regardless of the dynamics. The second calibration asks instead whether a model, run freely over a whole experiment, reproduces the two features that characterise it: its mean flow and the strength of its stop-and-go oscillations.

\paragraph{Protocol.} Each model is run \emph{open loop} over each whole experiment, from the observed state at $t_0=30$~s. Two features are compared with the data: the mean flow, and the \emph{flow variability}, i.e.\ the standard deviation of the number of cars crossing a detector in $10$~s, over the last two thirds of the run. The latter is high in stop-and-go traffic and zero in a stationary regime. The objective is the mean over the experiments of the squared relative errors of the two features. Each fit starts from the optimum of the simpler model (KW for DKW and CC, CC for DCC), so a damped model can do no worse than its undamped version.

\begin{table}[htbp]
\centering\small\setlength{\tabcolsep}{4.5pt}
\begin{adjustbox}{max width=\textwidth}
\begin{tabular}{llccccccc}
\toprule
Group & Model & objective & flow error & variability error & $v$ (m/s) & $w$ (m/s) & $\rho_{\max}$ (veh/km) & $\alpha$\\
\midrule
A--E & KW & 0.0139 & 8.7\,\% & 5.7\,\% & 6.5 & 3.2 & 152 & 1 \\
 & DKW & 0.0139 & 8.7\,\% & 5.7\,\% & 6.5 & 3.2 & 152 & 1.00 \\
\midrule
G--H & KW & 0.0120 & 1.7\,\% & 8.7\,\% & 7.4 & 10.4 & 122 & 1 \\
 & DKW & 0.0120 & 1.7\,\% & 8.7\,\% & 7.4 & 10.4 & 122 & 1.00 \\
\midrule
F & all & 0.2314 & 35.6\,\% & 32.4\,\% & \multicolumn{3}{c}{not identified} & 1.00 \\
\bottomrule
\end{tabular}
\end{adjustbox}
\caption{Macroscopic calibration: objective, mean relative errors on flow and flow variability, and calibrated parameters. CC and DCC are not shown: their optimum is worse than that of KW (see text).}
\label{tab:calib2}
\end{table}

\begin{figure}[htbp]
\centering
\includegraphics[width=0.66\textwidth]{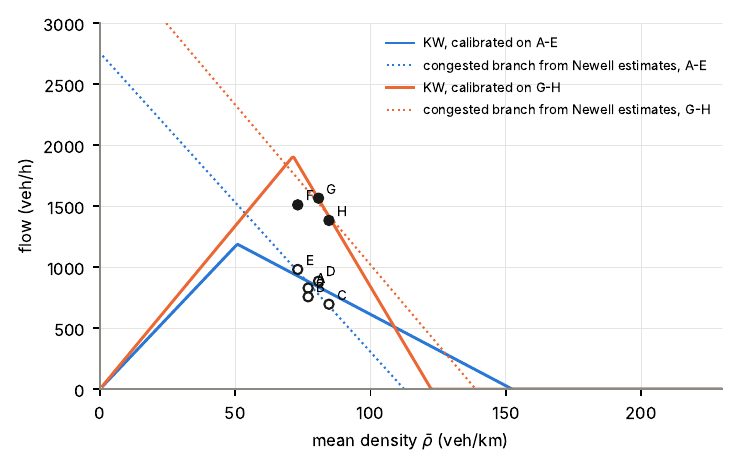}
\caption{Observed (density, flow) of the eight experiments (open circles A--E, filled F--H), KW diagrams from the macroscopic calibration (solid) and congested branches from the Newell estimates (dotted).}
\label{fig:calibfd}
\end{figure}

\begin{figure}[htbp]
\centering
\includegraphics[width=\textwidth]{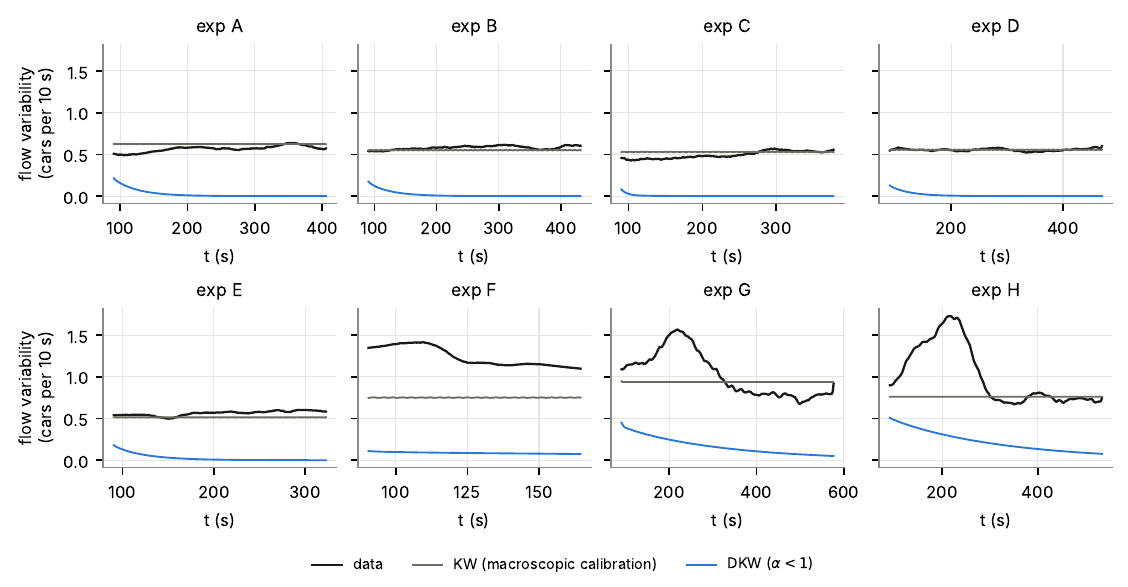}
\caption{Flow variability (standard deviation of $10$-s counts over a sliding $60$-s window) in the data and in open-loop runs of KW with the macroscopic calibration and of DKW with a damping weight $\alpha<1$ (the parameters of the short-term calibration). Damping removes the oscillations.}
\label{fig:calibfv}
\end{figure}

\begin{figure}[htbp]
\centering
\includegraphics[width=\textwidth]{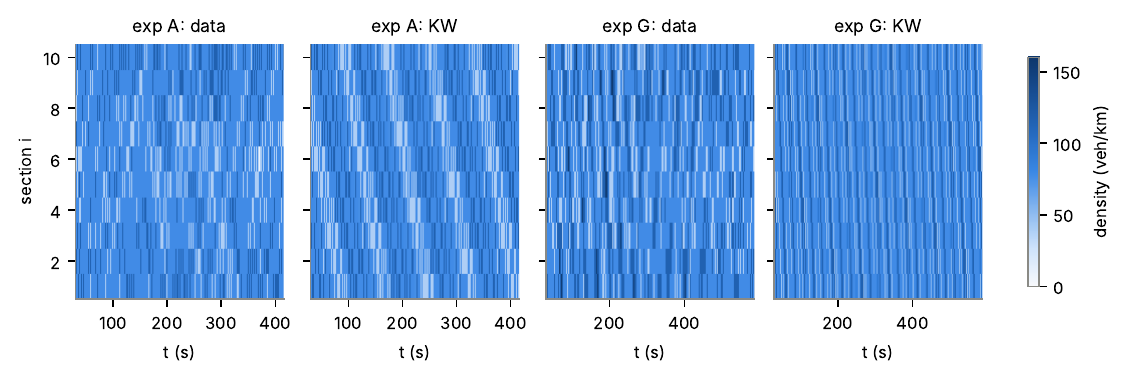}
\caption{Space-time density in experiments A and G: data and open-loop run of KW with the macroscopic calibration.}
\label{fig:calibst}
\end{figure}

\paragraph{Results} (Table~\ref{tab:calib2}, Figures~\ref{fig:calibfd}--\ref{fig:calibst}).
\begin{itemize}
\item \textbf{The optimal damping is $\alpha=1$ in every group}: DKW reduces to KW and DCC to CC. Any damping drives the flow variability to zero (Figure~\ref{fig:calibfv}), whereas the data keep stop-and-go waves until the end of every run.
\item \textbf{KW reproduces A--E and G--H well}: mean flow within $9\,\%$ (A--E) and $2\,\%$ (G--H), flow variability within $6$--$9\,\%$.
\item \textbf{The cruise-control models do worse than KW.} The optimum of CC has an objective of $0.034$ on A--E and $0.032$ on G--H, against $0.014$ and $0.012$ for KW (flow errors of $13$ and $9\,\%$, variability errors of $8$ and $12\,\%$). DCC again reduces to CC ($\alpha=1$). DCC$^*$, whose set speed is taken from DKW, coincides with CC when $\alpha=1$, so it brings nothing either. The speed cap regularises the waves (Theorem~\ref{thm:perCC}), which lowers the variability below the observed level. The reduction of the oscillations in G and H, caused by \emph{one} controlled vehicle, is not reproduced either: CC caps every vehicle from the start, and KW keeps a constant level.
\item \textbf{F is not reproduced}: its oscillations are too strong and too fast-growing for any of the models. The best compromise misses the flow by $36\,\%$.
\item The calibrated KW diagram (Figure~\ref{fig:calibfd}) has a gentler congested branch ($w=3.2$~m/s, $\rho_{\max}=152$~veh/km on A--E) than the microscopic Newell estimates ($w\approx6.6$~m/s, $1/\delta\approx112$~veh/km). Both pass through the observed points, whose density range is too narrow to fix the slope. With $26$~m sections, the section-level wave speed of the model need not equal the microscopic one.
\end{itemize}

\subsection{Conclusions of the calibration}

Together, the two calibrations separate what the data support from what they reject, and point to the main limitation of the models.

\begin{enumerate}
\item The \emph{static} part of the models is supported: a triangular congested branch is consistent with the flows of A--E and of G--H, and KW calibrated on flow and flow variability reproduces both within about $10\,\%$.
\item \emph{Damping} ($\alpha<1$) is favoured only by short-term prediction, where it acts as a smoother and is matched by a simple relaxation baseline. At the macroscopic level it is rejected: it removes the stop-and-go waves that the data keep.
\item The \emph{cruise-control} term, in the form studied here (a uniform speed cap at $\vb$), does not improve the fit. It is not a model of the experiments G and H, where a single vehicle is controlled.
\item \emph{Wave growth} (A--F) is out of reach of all four models: they are monotone and additively homogeneous, hence non-expansive (Proposition~\ref{prop:stab}). Reproducing the instability requires a non-monotone mechanism, for instance a response that depends on the rate of change of the downstream flow.
\end{enumerate}

\paragraph{Limits.} The calibration uses only $8$ experiments, at nearly the same density. The $26$~m sections hold $2$--$4$ cars, so counts are coarse. The set-speed delay of CC and DCC was rounded to the $0.5$~s grid. The open-loop runs start from a single state per experiment.

\FloatBarrier
%=====================================================================
\section{Summary}\label{sec:summary}

This section gathers the results of the paper. Table~\ref{tab:summary} gives them model by model, for identical sections.

\begin{table}[htbp]
\centering\footnotesize
\renewcommand{\arraystretch}{1.3}
\setlength{\tabcolsep}{3.7pt}
\begin{adjustbox}{max width=\textwidth}
\begin{tabular}{l>{\raggedright\arraybackslash}p{0.22\textwidth}>{\raggedright\arraybackslash}p{0.19\textwidth}>{\raggedright\arraybackslash}p{0.21\textwidth}>{\raggedright\arraybackslash}p{0.2\textwidth}}
\toprule
Model & Limit flow & Long-run regime & Simulations ($\Delta t=8$~s) & Arizona ring data\\
\midrule
KW & $\min\{v\rb,\ w(\rho_{\max}-\rb)\}$ & periodic, period $md_w$ (congested) or $md_v$ (free); no equalisation & oscillation persists; block stays full/empty & reproduces flow and oscillation level of the ring experiments\\
DKW & $\min\Big\{\dfrac{n_s}{\tau_v+\varepsilon},\dfrac{\nmax-n_s}{\tau_w+\varepsilon}\Big\}$ & uniform stationary solution; distance to it non-increasing & equalises in $6\cdot10^3$ to over $8\cdot10^4$~s; loses $12$--$70\,\%$ of flow & favoured by short-term prediction only; rejected at the macroscopic level\\
CC & $=\qb_\KW$ & periodic, period $\gcd(d_c+d_w,md_c,md_w)$; gap to KW bounded & halves the oscillation (random); no effect on the block & does not improve the fit\\
DCC & $\dfrac{\qb}{1+\frac{\varepsilon\qb}{\min(n_s,\,\nmax-n_s)}}$ & as DKW & equalises $1.2$ to over $4$ times faster than DKW; extra loss when $\rho_c<\rb<\rho_{\max}/2$ & rejected at the macroscopic level, as DKW\\
DCC$^*$ & $=\qb_\DKW$ & as DKW & set speed off the grid here & --\\
\bottomrule
\end{tabular}
\end{adjustbox}
\caption{Summary of the results for identical sections.}
\label{tab:summary}
\end{table}

All four models are special cases of one monotone recursion on cumulated flows, whose flows grow at a rate given by a minimum over three families of circuits of the ring. Damping enters this rate as an extra delay $\varepsilon=\Delta t(1-\alpha)/\alpha$ per arc (Theorem~\ref{thm:limit}). The speed cap at the asymptotic mean speed costs no flow in the long run and a bounded number of cars in the transient, and it shortens the period of the asymptotic regime. It cannot, however, equalise the density, because undamped models are periodic and a full/empty pattern is invariant. Damping is what equalises, at a flow cost set by the relaxation time. Combining both equalises faster than damping alone. Its extra flow loss in part of the congested regime disappears with the set speed of the damped diagram (DCC$^*$), provided the set-speed delay is compatible with the time grid (Section~\ref{sec:compare}). With $\Delta t=8$~s, $\varepsilon$ is large compared with the travel time of a section, which explains the large flow losses of the damped models in our simulations.

On the Arizona ring experiments (Section~\ref{sec:calib}), KW reproduces the mean flow and the level of the stop-and-go oscillations. Damping improves short-term predictions only as a smoother would, and the macroscopic calibration rejects it. The uniform speed cap does not improve the fit. The growth of the waves observed in most experiments is out of reach of all four models, as their non-expansiveness implies (Proposition~\ref{prop:stab}).

%=====================================================================
\section{Discussion and conclusions}\label{sec:discussion}

We close by discussing what the new models bring, how their results should be read, what they imply for practical speed control, where their limits lie, and how the work can be extended.

\paragraph{The new models.} The kinematic-wave model KW is classical, and its section-level form is a timed event graph. The three new models keep this structure and change one ingredient at a time. DKW relaxes the cumulated flow towards the kinematic-wave value, which models a gradual reaction of drivers and makes the dynamics leave the min-plus linear class while staying monotone and homogeneous. CC encodes a speed regulation as one extra arc in the event graph, which makes the effect of the regulation computable with the same tools as the uncontrolled traffic. DCC and DCC$^*$ combine both. The common recursion (R) shows that these models are not ad hoc variants: they are the natural family obtained by adding arcs and relaxation to Newell's rule, and every result proved for (R) holds for all of them.

\paragraph{Methodological lessons.} The common recursion makes every limit-flow formula a corollary of one theorem, and the simulations confirm them to four digits while filling the main gap of the theory, the speed of equalisation. The calibration exposes a pitfall: on sections holding a few cars, short-term prediction errors reward smoothing, so they must be compared with a smoothing baseline before conclusions are drawn about the dynamics. An interactive simulator of the four models accompanies the paper.

\paragraph{Practical implementation.} The results suggest several rules for implementing a cruise-control or variable-speed-limit strategy. First, the set speed should be the equilibrium speed of the local fundamental diagram, $\vb=\min\{v,\ w(\rho_{\max}/\rb-1)\}$, estimated online from the density measured by detectors or probe vehicles over a few minutes. In free flow the cap is inactive and harmless. Second, any smoothing of the set speed should be calibrated by its relaxation time rather than by a weight per time step, $\alpha=\Delta t/(\varepsilon+\Delta t)$. It should also be kept short compared with the travel time of a segment, since the flow loss grows with $\varepsilon$. Third, the set speed must be consistent with the time discretisation of the controller, or the loss of Remark~\ref{rem:grid} appears. Finally, a set speed taken from a degraded regime freezes the traffic at its degraded mean speed. When the uncontrolled traffic oscillates, a set speed taken from the stable fundamental diagram, as in DCC$^*$, is the natural candidate for recovering the flow lost to the waves.

\paragraph{Limitations.} The macroscopic models are monotone and nonexpansive, so they cannot represent the instability that creates stop-and-go waves. Their conclusions on equalisation concern the decay of existing non-uniformities, not the suppression of growing waves. The cap is applied to all vehicles. Convergence of the damped models is proved only for unit delays. The theory assumes delays on the time grid, the models ignore hysteresis and capacity drop, and the ring is closed. The calibration rests on eight experiments at nearly the same density, with coarse counts on short sections.

\paragraph{Perspectives.} Several extensions follow from this framework.
\begin{itemize}
\item \emph{On- and off-ramps.} Entry and exit ramps turn the ring into a corridor with sources and sinks, in which the number of cars varies. The limit-flow theorem must then be extended to merges and diverts \citep{farhi2005,gaubert1998}.
\item \emph{Cruise control with ramp metering.} With ramps, the speed cap on the mainline can be combined with ramp metering, which is one more constraint on the ramp counter. Coordinating both controls, as in \citet{hegyi2005}, could be studied with exact limit flows.
\item \emph{Heterogeneous sections.} Conditions (C1)--(C2) show when a single set speed suffices and suggest section-dependent set speeds otherwise.
\item \emph{Partial penetration.} Separate classes of equipped and unequipped cars, with different forward arcs, would model a fleet in which only some vehicles apply the cap.
\item \emph{Instability.} Reproducing wave growth requires leaving the class of monotone homogeneous recursions. Whether the cap still stabilises the traffic is then the question, which the companion paper addresses in a microscopic simulator.
\item \emph{Data.} Experiments over a wider range of densities, corridor data and mixed traffic would test the models beyond the ring.
\end{itemize}

\paragraph{Conclusion.} Cumulative-flow models of a ring road make the effect of a speed regulation computable. A cap at the equilibrium speed leaves the long-run flow unchanged and only shortens the period of the traffic pattern. Damping equalises the density at a flow cost fixed by its relaxation time. The combination equalises fastest. Real ring data confirm the fundamental diagram of the model but show waves that the model cannot generate, which calls for a test of the cap where waves grow. Extending the framework to corridors with ramps, where cruise control and ramp metering can be coordinated, is the natural next step.

\section*{Data availability}
The experimental data are the Arizona Ring Experiments Dataset \citep{ared2018}, publicly available under a CC BY-SA 3.0 licence. An interactive simulator of the four models is available at \url{https://nadir-farhi.github.io/HighwayEnv-Ring-Cruise-Control/macroscopic.html}.

\section*{Acknowledgements}
The author thanks Dr Fangyu Wu, Columbia University, for his help in making the Arizona Ring Experiments Dataset available.

\section*{Declaration of generative AI and AI-assisted technologies in the manuscript preparation process}
During the preparation of this work the author used Claude (Anthropic) in order to draft and revise text, to write and run the simulation and calibration code, to produce the data plots from those simulations and from the experimental data, and to check the references. After using this tool/service, the author reviewed and edited the content as needed and takes full responsibility for the content of the published article.

\renewcommand{\bibfont}{\small}
\setlength{\bibsep}{2pt plus 1pt}
\bibliographystyle{plainnat}
\bibliography{references}

\end{document}